\documentclass[a4paper,fleqn]{cas-dc}

\usepackage[authoryear]{natbib}

\usepackage{siunitx}
\usepackage{enumerate}
\usepackage{multirow}
\usepackage{adjustbox}
\usepackage{booktabs, csquotes}
\usepackage{float}
\usepackage{caption}
\usepackage{subcaption}
\usepackage{placeins}  % For \FloatBarrier
\usepackage{threeparttable}
\usepackage{enumitem}
\usepackage{algorithm}%
\usepackage{algorithmicx}%
\usepackage{algpseudocode}%
\graphicspath{ {./figs/} }
\usepackage{siunitx}   % For number alignment and formatting

\usepackage{tikz}
\usetikzlibrary{shapes.geometric, arrows.meta, positioning}

\tikzstyle{process} = [rectangle, rounded corners, minimum width=3.5cm, minimum height=1cm, text centered, draw=black, fill=blue!10]
\tikzstyle{mathprocess} = [rectangle, rounded corners, minimum width=3.5cm, minimum height=1cm, text centered, draw=black, fill=purple!15]
\tikzstyle{io} = [trapezium, trapezium left angle=70, trapezium right angle=110, minimum height=1cm, text centered, draw=black, fill=orange!30]
\tikzstyle{arrow} = [thick,->,>=stealth]

\def\tsc#1{\csdef{#1}{\textsc{\lowercase{#1}}\xspace}}
\tsc{WGM}
\tsc{QE}
\tsc{EP}
\tsc{PMS}
\tsc{BEC}
\tsc{DE}
\begin{document}
\let\WriteBookmarks\relax
\def\floatpagepagefraction{1}
\def\textpagefraction{.001}

\shorttitle{FFT-Based Denoising of Keta Basin Well Logs}

\shortauthors{H. Adams et~al.}

\title [mode = title]{Fast Fourier Transform-Based Denoising and Unsupervised Geological Interpretation of Well Logs: Stratigraphic and Facies Characterisation in Well C, Offshore Keta Basin}                      
\tnotemark[1]
% \tnotemark[1,2]

\tnotetext[1]{This document constitutes a segment of the outcomes derived from the doctoral research initiative, which received partial financial support from the Ghana National Petroleum Corporation (GNPC).}

% \tnotetext[2]{The second title footnote which is a longer text matter
%    to fill through the whole text width and overflow into
%    another line in the footnotes area of the first page.}

\author[1]{Hamdiya Adams}[
                    % type=editor,
                        % auid=000,bioid=1,
                        % prefix=Sir,
                        % role=Researcher,
                    orcid=0000-0002-4578-6815]

% % Corresponding author indication
% \cormark[1]


% \ead{cvr_1@tug.org.in}

% \ead[url]{www.cvr.cc, cvr@sayahna.org}

\credit{Conducted experiments, gathered data, and participated in the analysis and interpretation of results.
Created figures and tables to represent experimental data and findings.
Drafted sections of the manuscript, including the introduction and methodology}

\author[2]{Theophilus Ansah-Narh}[orcid=0000-0002-5792-3282]
\cormark[1]

% \author[2,3]{CV Rajagopal}[%
%    role=Co-ordinator,
%    suffix=Jr,
\ead{theophilus.ansah-narh@gaec.gov.gh}
% \ead[URL]{www.sayahna.org}

\credit{Contributed to the initial development and conceptualisation of the research project. 
Performed statistical analysis and contributed to the interpretation of the data.
Reviewed and provided critical input for revising the manuscript}

\author[1]{Daniel K. Asiedu}[orcid=0000-0001-7410-8223]

\credit{Provided substantial revisions and suggestions during the manuscript review process. 
Participated in administrative aspects, coordinating project logistics}

\author[1]{Bruce K. Banoeng-Yakubo}[orcid=0000-0001-5824-3169]

\credit{Provided oversight and guidance throughout the research project.
Secured funding for the research work}

\author[1]{Thomas Armah}[orcid=0000-0003-1852-7487]

\credit{Contributed to the final revision of the manuscript for clarity and coherence.
Assisted in project management and coordination}

\author[2]{Joseph B. Tandoh}[orcid=0000-0002-8398-1523]
\credit{Contributed critical feedback and revisions that improved the clarity and coherence of the manuscript}

% \author[3]{Rebecca Davis}[orcid=0009-0002-9103-8567]

\author[3]{Daniel Adjei}[orcid=0000-0003-0897-0207]

\credit{Also contributed to the final revision of the manuscript for clarity and coherence}

% \cormark[2]
% \fnmark[1,3]
% \ead{rishi@stmdocs.in}
% \ead[URL]{www.stmdocs.in}

% \affiliation[3]{organization={STM Document Engineering Pvt Ltd.},
%     addressline={Mepukada}, 
%     city={Malayinkil},
%     % citysep={}, % Uncomment if no comma needed between city and postcode
%     postcode={695571}, 
%     state={Trivandrum},
%     country={India}}
\affiliation[1]{organization={Department of Earth Science, University of Ghana},
    addressline={P. O. Box LG 58}, 
    city={Legon-Accra},
    % citysep={}, % Uncomment if no comma needed between city and postcode
    % postcode={1043 NX}, 
    country={Ghana}}

\affiliation[2]{organization={Ghana Space Science \& Technology Institute, Ghana Atomic Energy Commission},
    addressline={P. O. Box LG 80}, 
    city={Legon-Accra},
    % citysep={}, % Uncomment if no comma needed between city and postcode
    % postcode={1043 NX}, 
    country={Ghana}}
\affiliation[3]{organization={Institut de Chimie Physique, Universit\'{e} Paris Saclay / CNRS UMR8000},
    addressline={Rue Michel Magat},
    city={Orsay},
    citysep={ }, % Space between postcode and city
    postcode={91400},
    state={},
    country={France}}
% \affiliation[3]{organization={Department of Mathematics and Actuarial Science,
% Pentecost University},
%     addressline={Plot No. 4A}, 
%     city={Kaneshie, Accra},
%     citysep={}, % Uncomment if no comma needed between city and postcode
%     postcode={P. O. Box KN 1739}, 
%     state={},
%     country={Ghana}}
% % Address/affiliation
% \affiliation[2]{organization={Sayahna Foundation},
%     % addressline={}, 
%     city={Jagathy},
%     % citysep={}, % Uncomment if no comma needed between city and postcode
%     postcode={695014}, 
%     state={Trivandrum},
%     country={India}}

\cortext[cor1]{Corresponding author}
% \cortext[cor2]{Principal corresponding author}

% % Footnote text
% \fntext[fn1]{This is the first author footnote. but is common to third
% \fntext[fn2]{Another author footnote, this is a very long footnote and
%   it should be a really long footnote. But this footnote is not yet
%   sufficiently long enough to make two lines of footnote text.}

% % For a title note without a number/mark
% \nonumnote{This note has no numbers. In this work we demonstrate $a_b$
%   the formation Y\_1 of a new type of polariton on the interface
%   between a cuprous oxide slab and a polystyrene micro-sphere placed

\begin{abstract}
The interpretation of subsurface lithology and stratigraphic organisation from well logs is particularly challenging in data-limited offshore basins, where limited core availability restricts independent geological calibration. Noise-induced fluctuations can further obscure petrophysical patterns, complicating the identification of meaningful intervals through unsupervised analysis. This study examines the influence of frequency-domain signal conditioning on latent-space representation and geological characterisation using well-log measurements from Well C, Offshore Keta Basin. The methodology combines log-specific Fast Fourier Transform filtering, convolutional autoencoder-based representation learning, and K-means clustering to identify and organise multivariate petrophysical patterns. Filtering yielded estimated signal-to-noise ratio improvements of approximately 5--13 dB across the evaluated field logs. More significantly, clustering of the conditioned representations reduced depth-wise cluster transitions from 490 to 33 (93.3\%), while increasing mean transition-zone width from 3.5 to 53.1 m. The resulting clusters exhibited distinguishable petrophysical signatures associated with sandy shale and carbonate-rich intervals, with the latter showing clearer vertical localisation. These changes indicate that signal conditioning materially affects cluster fragmentation and the vertical organisation of petrophysical responses. The findings demonstrate the potential of the proposed analytical approach for characterising well-log patterns in settings where core-based calibration is limited, while independent geological validation and assessment across additional wells remain necessary.
\end{abstract}

% \includegraphics{figs/grabs.pdf}

% \begin{highlights}
% \item FFT-based denoising enhances stratigraphic coherence in noisy offshore well logs.
% \item Latent-space clustering reveals depth-consistent stratigraphic units without supervision.
% \item Denoised logs reduce noise-driven facies fragmentation and spurious boundaries.
% \item Petrophysical contrasts enable robust Sandy Shale and Carbonate facies separation.
% \item The workflow improves geological interpretation in data-limited sedimentary basins.
% \end{highlights}

% Keywords

\maketitle

\section{Introduction}

Well logs are indispensable tools in subsurface geological interpretation, providing continuous in-situ measurements of lithological, petrophysical, and stratigraphic attributes \citep{ghosh2022review,asquith2004basic,asquith1982basic}. They are particularly valuable in offshore sedimentary basins, where direct geological observations from cores may be limited or unavailable. Core data provide physical evidence of lithology, sedimentary structures, grain-size characteristics, and depositional features, making them an important source of independent information for calibrating interpretations derived from geophysical measurements. Where core recovery is absent or insufficient, geological characterisation must rely more heavily on indirect measurements, including gamma-ray, density, neutron porosity, sonic, and resistivity logs. Although these measurements provide valuable information about subsurface properties, their responses do not constitute direct observations of lithology or facies. Their geological interpretation consequently depends on the consistency of the measured responses, the relationships among different logging variables, and the availability of suitable geological constraints.

This limitation is particularly relevant to underexplored offshore basins, including the Keta Basin, where the availability of core-based geological information can restrict independent calibration of well-log interpretations. Without adequate core control, distinguishing lithological variations and identifying stratigraphically meaningful intervals from petrophysical measurements become more challenging. Similar log responses may arise from different combinations of mineral composition, porosity, fluid content, and depositional characteristics. Consequently, interpretations based exclusively on well logs may contain uncertainty, particularly where lithological heterogeneity and overlapping petrophysical signatures complicate the distinction between geological units. The absence of core data therefore creates a need to extract as much reliable geological information as possible from the available measurements, while recognising that interpretations derived from logs remain indirect and require independent validation where suitable geological evidence becomes available.

The challenge is compounded by the fact that well-log measurements are not free from data-quality problems. Noise and other disturbances may arise from environmental effects, tool malfunctions, borehole irregularities, and limitations during data acquisition \citep{serra1988fundamentals}. These disturbances can introduce artificial fluctuations, distort the measured responses, and obscure variations associated with facies transitions, bedding boundaries, and stratigraphic discontinuities \citep{honorio2012well}. In high-resolution studies, this presents a particular difficulty because genuine geological variations and unwanted signal fluctuations may occur over similar depth scales. A measured change in gamma-ray, density, neutron porosity, or sonic response may therefore reflect an actual petrophysical variation, an acquisition-related disturbance, or a combination of both. The distinction is important because excessive attenuation of local variations may remove geological information, whereas insufficient filtering may preserve fluctuations that complicate the identification of meaningful multivariate patterns.

The implications of noisy measurements are especially important when core-based calibration is unavailable. Under such conditions, the interpretation cannot readily be checked against direct lithological observations, and the reliability of the resulting geological groupings depends substantially on the quality of the available log data. Noise may affect not only the appearance of individual log profiles but also the statistical relationships among logging variables. These effects can propagate into subsequent analytical procedures, including dimensionality reduction and unsupervised clustering, potentially producing fragmented representations and inconsistent depth-wise groupings. Thus, improving the quality of the input measurements is not simply a matter of producing smoother log curves. It is also important to establish whether signal conditioning changes the multivariate structure from which geological patterns are subsequently identified. This provides the principal motivation for examining denoising in conjunction with representation learning and unsupervised interpretation, particularly in settings where independent geological calibration is restricted.

Recent developments in machine learning have expanded the range of approaches available for addressing well-log data-quality problems and extracting subsurface information. These approaches extend beyond conventional property prediction to include the generation, reconstruction, imputation, and detection of anomalous log responses. For example, sequence-based generative adversarial networks have been developed to generate synthetic well logs and reconstruct missing measurements while accounting for the sequential relationships within depth-indexed data \citep{AlFakih2025GAN}. More recently, pre-trained time-series foundation models have been investigated for basin-agnostic well-log imputation and anomaly detection, demonstrating the potential of transfer-ready representations for analysing logs across different geological settings \citep{Koeshidayatullah2026Foundation}. Generative approaches have also been applied to anomaly detection, with ensemble GANs providing a means of identifying deviations in well-log responses while accounting for the complexity of subsurface heterogeneity \citep{AlFakih2026EGAN}. Collectively, these studies demonstrate the increasing importance of data-driven approaches for improving the completeness, consistency, and interpretability of well-log datasets.

Machine-learning applications have also addressed the estimation of petrophysical properties from conventional logging measurements. For instance, random forest and decision-tree models have been employed to estimate formation electrical resistivity from other well-log variables \citep{AlFakih2023Resistivity}. Similarly, supervised and unsupervised learning approaches have been investigated for predicting reservoir properties, including total porosity, effective porosity, and shale volume, using measurements from multiple North Sea wells \citep{AlFakih2023NorthSea}. Recent work on property-to-property translation and facies--property relationships further illustrates the growing use of generative learning for reservoir characterisation and geomodelling \citep{AlFakih2026Pix2Geo}. These developments provide a broader context for the application of machine learning to subsurface interpretation. Nevertheless, data imputation, anomaly detection, and property prediction address different analytical objectives from the attenuation of unwanted fluctuations in measured signals. In particular, reconstructing missing measurements or predicting a target property does not, by itself, establish whether the original log signals have been adequately conditioned for subsequent geological interpretation.

Several signal-processing techniques have therefore been investigated for reducing noise in well-log measurements, including moving-average filters, median filters, Savitzky--Golay filters, and wavelet-based denoising \citep{aftab2022robust,roy2020optimal,moosavi2018comparison,zhang2018improved,baba2014enhancing,georgi1990application}. These methods differ in their filtering mechanisms and their sensitivity to parameter selection. Moving-average and median filters operate over local neighbourhoods and may suppress short-scale variations when relatively large windows are used. Savitzky--Golay filtering preserves local polynomial trends, but its performance depends on the selected window length and polynomial order. Wavelet-based approaches offer joint localisation in the depth and frequency domains \citep{to2009wavelet}, although their behaviour is influenced by the choice of wavelet basis, decomposition level, and thresholding strategy. Consequently, the effectiveness of these techniques depends on the characteristics of the measured signal and the filtering configuration adopted. In heterogeneous geological intervals, particular care is required to avoid attenuating meaningful petrophysical variations alongside unwanted fluctuations.

The Fast Fourier Transform (FFT) provides a frequency-domain framework for examining and filtering measured signals. By transforming depth-indexed well-log measurements into their spectral representations, FFT enables the identification and selective attenuation of frequency contributions according to a prescribed filtering criterion \citep{pfister2017discrete,marple1999computing,oppenheim1999discrete}. The inverse transform subsequently reconstructs the filtered signal in the original depth domain. This formulation provides a systematic means of modifying the spectral content of well logs while retaining broader depth-dependent variations. FFT-based techniques have been applied in seismic and geophysical signal processing \citep{kazemnia2024seismic,elboth2010time}, although their integration with subsequent representation learning and unsupervised geological interpretation of petrophysical logs remains an important area of investigation. It is also important to recognise that high-frequency contributions are not exclusively associated with noise, since genuine thin beds, sharp lithological contacts, and other local geological variations may also contribute to the high-frequency spectrum. The filtering procedure must therefore be assessed in relation to its effects on the reconstructed log profiles and their subsequent geological interpretation.

Despite advances in machine-learning-based well-log reconstruction, anomaly detection, and petrophysical prediction, the relationship between signal conditioning and the organisation of learned representations has received comparatively less attention. This issue is particularly relevant where core-based geological calibration is unavailable, since the interpretation of subsurface patterns depends substantially on the information contained in the measured logs. In such settings, the effects of noise may extend beyond individual log profiles to influence the multivariate relationships and latent representations used for unsupervised geological characterisation. In particular, the extent to which FFT-based filtering influences the structure of latent representations, the fragmentation of depth-wise clusters, and the resulting petrophysical characterisation requires further investigation. Improvements in the visual smoothness of individual logs do not necessarily translate into more coherent multivariate representations or more interpretable geological groupings. It is therefore necessary to examine the downstream consequences of signal conditioning rather than evaluate denoising exclusively through changes in the reconstructed signals.

Against this background, this study investigates FFT-based denoising as an upstream signal-conditioning step within an integrated unsupervised learning framework, using well-log measurements from Well C, Offshore Keta Basin. The study is motivated by two related constraints: the limited availability of core-based geological information for independent calibration and the presence of noise in the available petrophysical measurements. These constraints make it important to examine whether the conditioning of measured signals can improve the organisation of information used for geological interpretation. The analysis focuses on the extent to which filtering affects the learned representations, the depth-wise distribution of clusters, and the petrophysical characteristics associated with the resulting groupings. The resulting interpretations are treated as log-derived geological characterisations rather than substitutes for direct core-based facies identification.

The key objectives are threefold:
\begin{enumerate}[label=\roman*)]
    \item to develop a reproducible FFT-based denoising workflow for multivariate well-log measurements;
    \item to evaluate the filtering procedure using raw-log comparisons and controlled synthetic benchmarks; and
    \item to investigate how FFT-based signal conditioning influences latent-space representation, unsupervised clustering, and the resulting stratigraphic and facies characterisation.
\end{enumerate}

The principal contribution is the integration of frequency-domain signal conditioning with convolutional autoencoder-based representation learning and KMeans clustering to examine the implications of denoising for unsupervised geological interpretation. Rather than treating denoising solely as an isolated signal-reconstruction task, the study evaluates its influence on the organisation of multivariate petrophysical responses and the vertical distribution of the resulting clusters. In doing so, it investigates the extent to which improved signal conditioning can support the extraction of interpretable petrophysical patterns from well logs in a geological setting where independent core-based calibration is limited. The study does not assume that clustering alone establishes definitive lithological boundaries; instead, it examines the geological consistency of the resulting groupings through their depth distribution and associated petrophysical responses.

The remainder of this paper is organised as follows. Section~\ref{sec:study_area} introduces the geological and depositional context of the Offshore Keta Basin, providing the stratigraphic framework within which the analysed well logs were acquired. Section~\ref{sec:dataset} describes the well-log dataset, including the petrophysical variables considered and their preprocessing prior to analysis. The methodological framework is presented in Section~\ref{sec:methods}, detailing the FFT-based denoising strategy, correlation analysis, convolutional autoencoder architecture, latent-space visualisation, and unsupervised clustering workflow. Section~\ref{sec:RnD} presents and discusses the results, focusing on denoising performance, changes in correlation structure, latent-space organisation, and the stratigraphic and facies implications of clustering derived from raw and denoised logs. Finally, Section~\ref{sec:conc} synthesises the key findings, discusses geological implications and methodological limitations, and outlines directions for future research.

\section{Study Area: Offshore Keta Basin}\label{sec:study_area}

\begin{figure*}[htbp!]
    \centering
    \includegraphics[width=\textwidth]{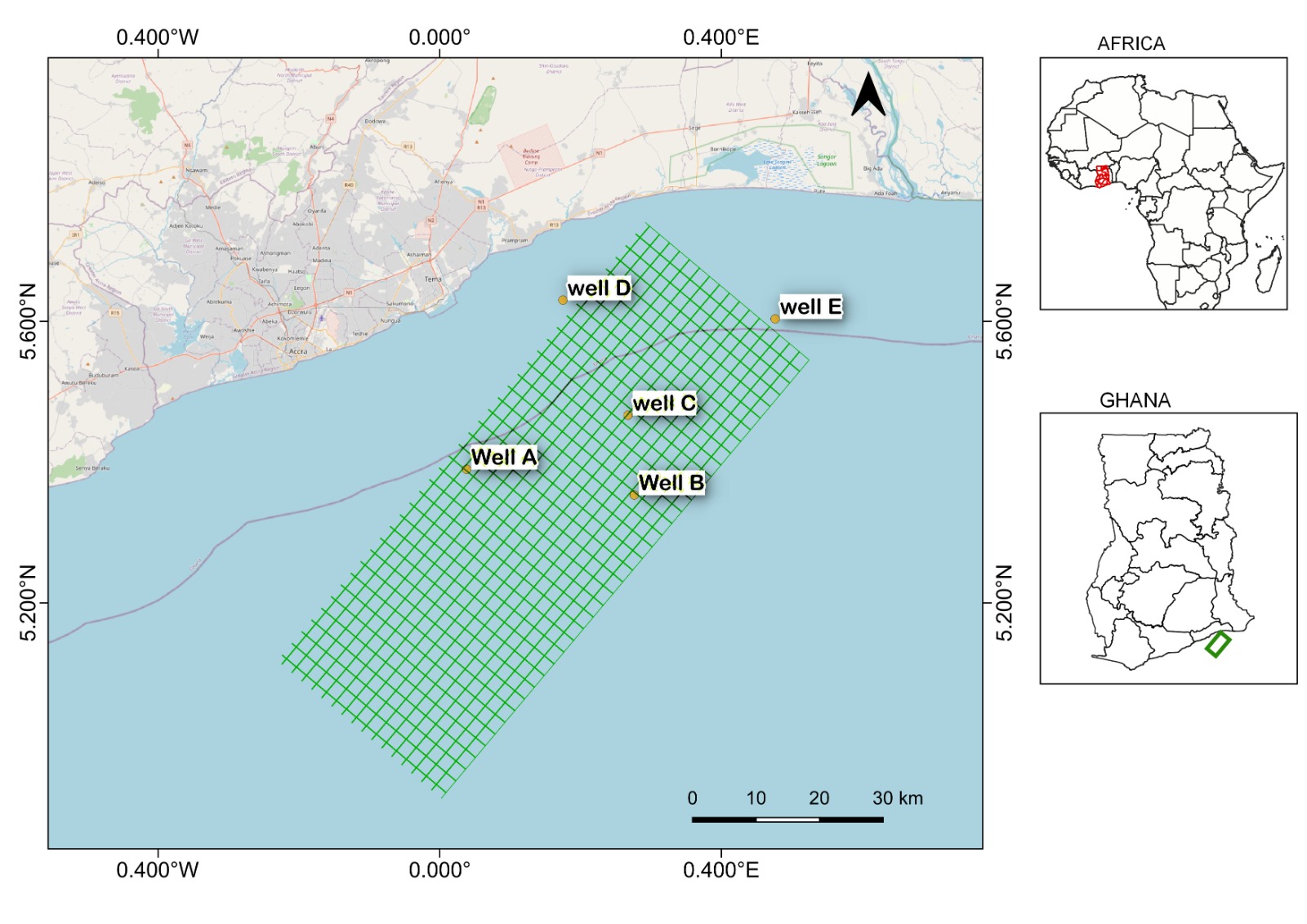} % 
    \caption{ Location map of the offshore Keta Basin, southeastern Ghana. The green grid delineates the survey area within the basin.
    Five wells (A–E) are marked across the offshore section. Insets show the regional context: (top right) the location of Ghana within West Africa, and (bottom right) the location of the Keta Basin within Ghana.}
    \label{fig:study_area}
\end{figure*}

\subsection{Regional tectonic and sedimentary context}

The separation of the South American and African continents approximately 200 million years ago marked the initial rifting phase that culminated in the opening of the Atlantic Ocean. The equatorial segment of the Atlantic, however, only began to open around 112 million years ago \citep{mascle1987evidence, blarez1988shallow, matos1992northeast}.
This rifting process, driven by plate tectonic divergence, played a pivotal role in shaping the present-day configuration of the continental margins.
Transform faulting and shear tectonics, particularly along mid-ocean ridges, facilitated the progressive fragmentation of Gondwana and the emergence of new ocean basins.

This geological evolution led to the development of three principal offshore sedimentary basins in Ghana: the Tano Basin, the Saltpond Basin, and the Eastern or Accra-Keta Basin. 
These basins are part of the larger Gulf of Guinea province, which extends from the Ivory Coast to the Niger Delta \citep{brownfield2006geology}. 
The Gulf of Guinea itself is a wrench-modified Atlantic margin province encompassing the Ivory Coast Basin, the Ghanaian offshore basins, and the Dahomey Embayment \citep{brownfield2016assessment}.
Its tectonic history is defined by a tripartite rift evolution pre-rift (Upper Proterozoic to Upper Jurassic), syn-rift (Upper Jurassic to Lower Cretaceous), and post-rift (Upper Cretaceous to Holocene), each with distinct depositional and structural regimes \citep{adda2013petroleum}.

The pre-rift stage, represented by the Precambrian and early Palaeozoic rocks, includes formations such as the Buem Group and basement complexes observed in both the Volta and Keta basins \citep{hayford2008cretaceous}.
In the Volta Basin, these comprise Proterozoic to Cambrian cratonic sequences overlying granitic and metamorphic basement.
The Buem Formation is particularly notable for its assemblage of shales, volcanics, and arenites, indicative of complex pre-rift depositional settings \citep{carney2010lithostratigraphy}. 
The syn-rift phase is marked by extensional faulting, dolerite intrusions, and tectonic subsidence hallmarks of rift-related deformation.
Subsequently, the post-rift period is typified by widespread sedimentation and erosion in the Gulf of Guinea, reflecting relative tectonic quiescence and high sediment influx.

\subsection{Geological setting of the Keta basin}

The Keta Basin is one of Ghana's four principal sedimentary basins, comprising three offshore basins (Tano, Saltpond, and Keta) and the inland Voltaian Basin \citep{lambon2020}. Covering an area of approximately 33,900~km\textsuperscript{2} with about 1,900~km\textsuperscript{2} onshore, the Keta Basin is predominantly offshore and situated along the southeastern coast of Ghana. Structurally, it is bounded by the Romanche Fracture Zone to the west and the Chain Fracture Zone to the east. These fracture zones exert a first-order control on basin architecture, sedimentation, and hydrocarbon system development.

Despite being relatively underexplored compared to the Tano Basin, the Keta Basin is geologically significant due to its shared tectonic evolution with other West African marginal basins. It originated during the final rifting stages of the South Atlantic, as South America drifted away from Africa \citep{falufosi2021geology}. This tectonic kinship suggests that the Keta Basin likely received similar sedimentary influxes and experienced analogous depositional environments. The basin's substratum comprises a Precambrian crystalline basement overlain by pre-rift sediments from the Triassic and Jurassic periods. 
Regional tectonism, particularly syn-transform faulting and subsequent erosion has resulted in the removal of over 3,000~m of material in some parts of the basin, evidencing significant post-depositional modification.

Of particular interest are Cretaceous formations, which serve as both source and reservoir rocks and represent the principal targets for hydrocarbon exploration. 
The Keta Basin also forms the western sector of the broader Dahomeyan Embayment, extending into Togo, Benin, and southwestern Nigeria. Its stratigraphic succession encompasses Precambrian pre-rift units, syn-rift sedimentary packages, and extensive post-rift deposits extending into the Tertiary, indicating a mature petroleum system \citep{akpati1978geologic}.

This study specifically focuses on the offshore domain of the Keta Basin. The area under investigation lies between latitudes $3^{\circ}35^{\prime}42^{\prime\prime}$ and
$6^{\circ}12^{\prime}39^{\prime\prime}$~N, and longitudes
$-0^{\circ}45^{\prime}48^{\prime\prime}$ and
$2^{\circ}00^{\prime}61^{\prime\prime}$~E. Although five offshore well locations (Wells A–E) are identified within the study area (Fig.~\ref{fig:study_area}), the availability of petrophysical data suitable for the present analysis is limited. Specifically, only Well C provides a sufficiently complete and depth-continuous logging dataset for the proposed investigation. Consequently, Well C was selected as the sole analytical dataset, as its logging coverage and measurement continuity provide a suitable basis for evaluating the proposed FFT-based denoising and unsupervised learning framework. The remaining well locations are shown in Fig.~\ref{fig:study_area} to provide the broader spatial context of the investigation but are not included in the quantitative analysis.

\section{Data Description}
\label{sec:dataset}

The Well C dataset comprises $11,195$ samples spanning a depth interval from $1358.34$ to $3064.31$~m above mean sea level, recorded at uniform vertical increments. The logging suite includes conventional and specialised geophysical measurements that capture complementary aspects of formation properties and borehole conditions. The variables considered in this study are described below:

\begin{enumerate}[label=\roman*)]

    \item Gamma Ray (GR): Measures natural radioactivity and is primarily used to estimate shale content and identify lithological variations.

    \item Bulk Density (RHOZ): Measures formation bulk density, reflecting contributions from the rock matrix and pore fluids. It is useful for assessing porosity and differentiating between lithological units.

    \item Neutron Porosity (NPHI): Estimates formation hydrogen content, which is commonly associated with fluid-filled pore spaces. It is frequently interpreted alongside bulk density to support porosity estimation and lithological identification.

    \item Sonic Travel Time (DT): Measures the interval transit time of acoustic waves through the formation. It provides information on formation velocity, porosity and lithological characteristics.

    \item Spontaneous Potential (SP): Measures naturally occurring electrical potential differences between the borehole and surrounding formations. It is commonly used for bed-boundary identification and qualitative assessment of formation permeability.

    \item Photoelectric Factor (PEFZ): Provides an indication of the effective atomic number of the formation, supporting lithological discrimination, particularly where density and porosity responses are similar.

    \item Spectral Gamma Components (THOR, URAN, POTA): Represent the concentrations of thorium, uranium and potassium, respectively. These measurements provide additional information for mineralogical characterisation and shale typing.

    \item Bit Size (BS), Borehole Caliper (HCAL) and Borehole Deviation (DEVI): These measurements provide information on borehole geometry and drilling conditions. They are useful for identifying borehole enlargements, washouts and deviations that may influence the reliability of other logging measurements.

    \item Array Induction Horizon Transforms (AHT10--AHT90): Represent depth-aligned resistivity attributes derived from the array induction tool response at different vertical sampling windows (10--90 units). The multiple channels provide resistivity information at different vertical scales, allowing the characterisation of formation-scale electrical variations and the assessment of short-wavelength fluctuations in the measured responses.

\end{enumerate}

The statistical characteristics of the petrophysical measurements are summarised in Table~\ref{tab:stats}. The GR values range from $10.95$ to $119.42$~API, with a mean of approximately $54.5$~API, indicating considerable variation in natural radioactivity across the logged interval. 
NPHI exhibits substantial variability, with a mean of $0.29$ and a standard deviation of $0.15$, reflecting variations in formation porosity and hydrogen content. RHOZ has a mean value of approximately $2.44$~g/cm$^{3}$, while DT ranges from $51.05$ to $142.46$~$\mu$s/ft, indicating differences in the acoustic properties of the formations.
The SP measurements exhibit both positive and negative excursions, ranging from $-39.39$ to $43.44$~mV, consistent with variations in electrochemical responses across the logged formations. 
The PEFZ, which ranges from $1.59$ to $5.22$~barns/electron, provides additional discrimination in the petrophysical responses associated with different mineralogical compositions.

\begin{table*}[ht!]
\centering
\caption{Summary statistics of petrophysical measurements}
\label{tab:stats}
\begin{tabular}{lrrrrrrrr}
\toprule
Log & Count & Mean & Std Dev & Min & 25\% & 50\% & 75\% & Max \\
\midrule
M\_DEPTH & 11195 & 2211.32 & 492.54 & 1358.34 & 1784.83 & 2211.32 & 2637.82 & 3064.31 \\
AHT10 & 11195 & 8.37 & 27.96 & 0.68 & 1.18 & 2.12 & 6.55 & 1095.98 \\
AHT20 & 11195 & 6.50 & 16.12 & 0.60 & 1.00 & 2.00 & 5.96 & 533.70 \\
AHT30 & 11195 & 4.88 & 7.11 & 0.57 & 0.98 & 1.93 & 5.72 & 101.19 \\
AHT60 & 11195 & 4.56 & 6.46 & 0.57 & 1.01 & 2.00 & 5.50 & 108.26 \\
AHT90 & 11195 & 3.92 & 4.97 & 0.54 & 0.93 & 1.91 & 4.99 & 78.98 \\
BS & 11195 & 12.25 & 0.00 & 12.25 & 12.25 & 12.25 & 12.25 & 12.25 \\
DEVI & 11195 & 2.04 & 0.76 & 0.83 & 1.35 & 1.94 & 2.45 & 4.50 \\
DT & 11195 & 98.45 & 24.11 & 51.05 & 75.31 & 104.38 & 119.41 & 142.46 \\
GR & 11195 & 54.54 & 19.74 & 10.95 & 45.04 & 58.46 & 67.26 & 119.42 \\
HCAL & 11195 & 12.25 & 0.59 & 11.30 & 11.86 & 12.19 & 12.48 & 21.08 \\
NPHI & 11195 & 0.29 & 0.15 & $-0.01$ & 0.19 & 0.33 & 0.42 & 0.64 \\
PEFZ & 11195 & 3.23 & 0.45 & 1.59 & 2.94 & 3.19 & 3.51 & 5.22 \\
POTA & 11195 & 0.01 & 0.00 & 0.00 & 0.01 & 0.01 & 0.02 & 0.04 \\
RHOZ & 11195 & 2.44 & 0.12 & 1.99 & 2.34 & 2.43 & 2.55 & 2.74 \\
SP & 11195 & $-11.06$ & 14.00 & $-39.39$ & $-19.40$ & $-9.98$ & $-2.63$ & 43.44 \\
THOR & 11195 & 5.74 & 2.20 & 0.14 & 4.37 & 6.48 & 7.34 & 10.49 \\
URAN & 11195 & 0.85 & 0.58 & $-1.82$ & 0.44 & 0.86 & 1.23 & 5.10 \\
\bottomrule
\end{tabular}
\end{table*}

The combined logging suite provides a multivariate representation of formation properties, with measurements exhibiting different physical sensitivities and degrees of variability. This provides the basis for investigating the effects of frequency-domain denoising on individual log responses and their multivariate relationships, followed by representation learning, unsupervised clustering and log-derived facies characterisation. The subsequent analyses therefore examine how signal conditioning influences the preservation of petrophysical information and the vertical organisation of the resulting stratigraphic interpretations.

\section{Methods}
\label{sec:methods}

\subsection{FFT-based denoising pipeline}
\label{sec:fft-denoising}

\begin{figure*}[htbp!]
    \centering
    \includegraphics[width=\textwidth]{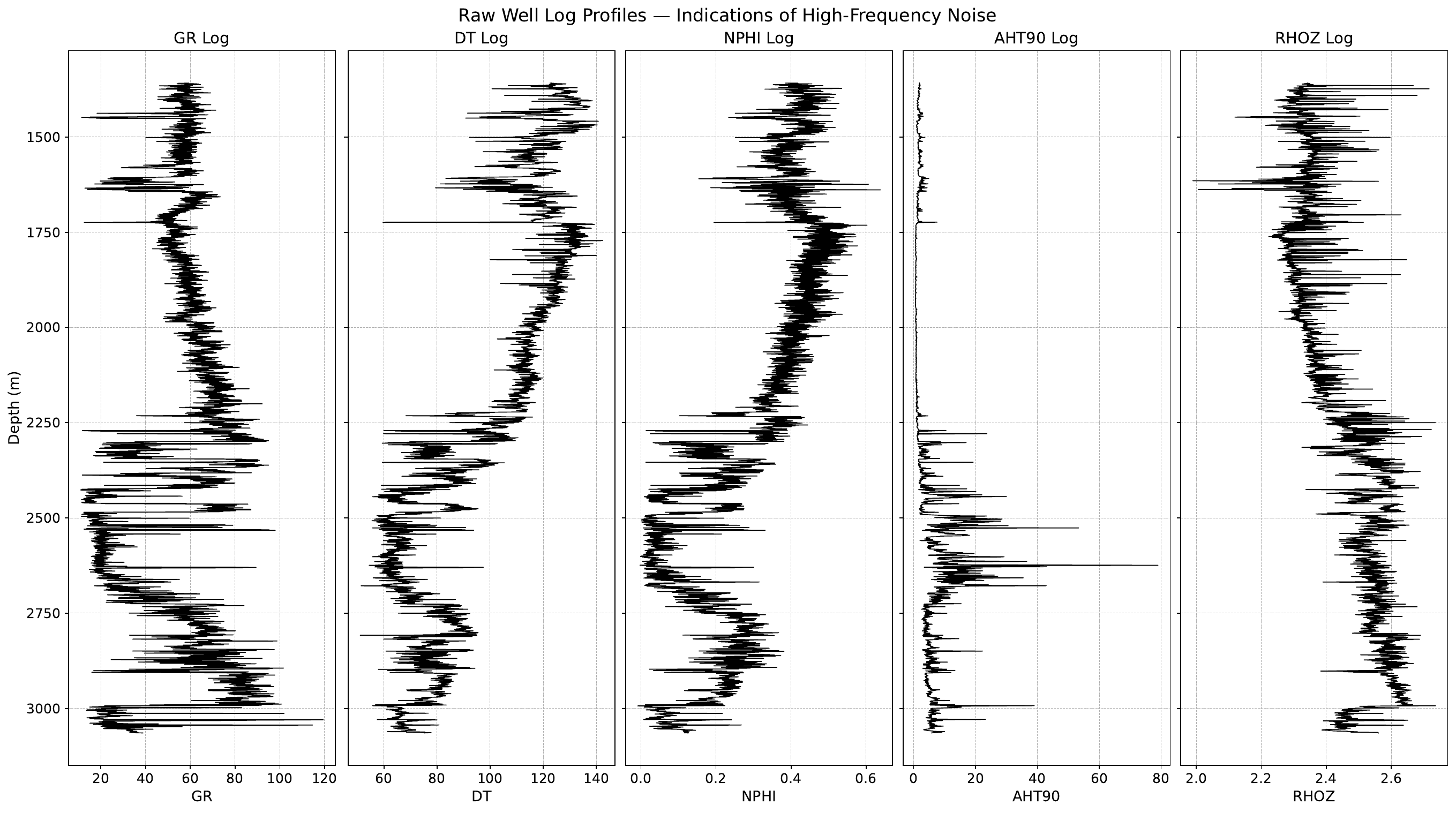}
    \caption{Raw well-log responses from the offshore Keta Basin illustrating short-wavelength fluctuations across GR, DT, NPHI, RHOZ and AHT90. The observed variations motivate the investigation of frequency-domain filtering to attenuate selected high-frequency components while retaining the dominant depth-dependent signal structure.}
    \label{fig:raw_logs}
\end{figure*}

Well-log measurements are frequently affected by short-wavelength fluctuations arising from tool vibrations, borehole irregularities, electronic interference and acquisition-related artefacts \citep{georgi1990application, serra1988fundamentals}. Such fluctuations can complicate the identification of geological features, including thin beds, lithological contacts and variations in formation properties, particularly in heterogeneous sedimentary environments characterised by rapid facies transitions. However, high-frequency components are not exclusively associated with measurement noise. Genuine geological features, such as thin beds and sharp lithological contacts, may also produce short-wavelength variations in well-log responses. Consequently, the frequency content of a signal alone cannot establish whether a particular component is geological or acquisition-related.

A visual inspection of the raw log responses (Fig.~\ref{fig:raw_logs}), including GR, DT, NPHI, RHOZ and AHT90, reveals pronounced short-wavelength oscillations over narrow depth intervals. These fluctuations may reflect acquisition-related disturbances, although genuine small-scale geological variability cannot be excluded from visual inspection alone. For instance, the GR and DT logs exhibit rapid variations that complicate the identification of broader depth-dependent trends, while the NPHI and RHOZ logs show abrupt fluctuations that may obscure petrophysical contrasts. Such variability can also influence subsequent quantitative analyses, including correlation assessment, dimensionality reduction and unsupervised facies classification \citep{moosavi2018comparison, honorio2012well}. The observed responses therefore motivate the investigation of frequency-domain filtering as a means of attenuating selected short-wavelength components and examining their influence on the subsequent geological interpretation.

To investigate the influence of these fluctuations, this study employs a denoising strategy based on the FFT.
The FFT provides an efficient computational implementation of the Discrete Fourier Transform (DFT), allowing a depth-indexed signal to be represented in terms of its constituent spatial-frequency components. This representation provides a means of modifying selected spectral contributions before reconstructing the signal in the depth domain. FFT-based filtering is computationally efficient and has been applied in several geophysical signal-processing applications, including seismic and microseismic data analysis \citep{pfister2017discrete, marple1999computing, oppenheim1999discrete}.

For a discrete well-log signal $x[n]$ containing $N$ samples, the DFT is defined as

\begin{equation}
    X[k] =
    \sum_{n=0}^{N-1}
    x[n]\exp\left(-j\frac{2\pi kn}{N}\right),
    \quad k=0,1,\ldots,N-1,
    \label{eq:dft}
\end{equation}

\noindent where $X[k]$ is the complex Fourier coefficient associated with frequency index $k$, and $j=\sqrt{-1}$. The original signal can be reconstructed through the inverse discrete Fourier transform (IDFT):

\begin{equation}
    x[n] =
    \frac{1}{N}
    \sum_{k=0}^{N-1}
    X[k]\exp\left(j\frac{2\pi kn}{N}\right).
    \label{eq:idft}
\end{equation}

For well-log measurements, the independent variable is depth rather than time. Accordingly, the frequency components are interpreted in terms of spatial frequency along the wellbore. Let $\Delta z$ denote the uniform depth-sampling interval. The corresponding discrete frequency associated with index $k$ is

\begin{equation}
    f_k =
    \begin{cases}
        \dfrac{k}{N\Delta z}, & 0 \leq k \leq \lfloor N/2 \rfloor, \\[6pt]
        \dfrac{k-N}{N\Delta z}, & \lfloor N/2 \rfloor < k < N,
    \end{cases}
    \label{eq:frequency_axis}
\end{equation}

\noindent where $f_k$ is expressed in cycles per unit depth. The corresponding Nyquist frequency is $f_{\mathrm{Nyq}}=1/(2\Delta z)$, representing the highest spatial frequency resolvable from the sampled log. This frequency representation provides the basis for identifying spectral components according to their position along the spatial-frequency axis.

The filtering procedure is applied independently to each selected well log. This is important because different measurement types, such as GR, DT, NPHI and RHOZ, describe different formation properties and may exhibit distinct spectral characteristics. A common filtering configuration may therefore produce different responses across the logging suite. To accommodate these differences, a log-specific filtering configuration, denoted by $\theta_i$, is assigned to the $i$-th log. The configuration determines how the Fourier coefficients are modified before signal reconstruction.

In general, the filtered Fourier representation is expressed as

\begin{equation}
    \widetilde{X}_i[k]
    =
    H_i[k;\theta_i]X_i[k],
    \label{eq:frequency_filter}
\end{equation}

\noindent where $H_i[k;\theta_i]$ denotes the spectral filtering mask or weighting function associated with the $i$-th log. Its precise form depends on the filtering criterion implemented. For an ideal low-pass filter based on a spatial-frequency cutoff, the mask takes the form

\begin{equation}
    H_i[k;\theta_i] =
    \begin{cases}
        1, & |f_k| \leq f_{c,i}, \\[4pt]
        0, & |f_k| > f_{c,i},
    \end{cases}
    \label{eq:lowpass_mask}
\end{equation}

\noindent where $f_{c,i}$ is the cutoff spatial frequency assigned to the $i$-th log. The use of $|f_k|$ ensures that positive and negative frequency components are treated consistently. This symmetry preserves the conjugate symmetry of the Fourier coefficients of a real-valued signal and, consequently, permits reconstruction of a real-valued well-log response. Equation~\eqref{eq:lowpass_mask} describes the frequency-cutoff formulation; it should be distinguished from amplitude-based spectral thresholding, in which coefficients are selected according to their magnitudes rather than their positions on the frequency axis.

The filtered signal is recovered through the inverse FFT:

\begin{equation}
    \widetilde{x}_i'[n]
    =
    \frac{1}{N}
    \sum_{k=0}^{N-1}
    \widetilde{X}_i[k]
    \exp\left(j\frac{2\pi kn}{N}\right).
    \label{eq:filtered_signal}
\end{equation}

Prior to transformation, each log is standardised to reduce differences in numerical scale. For the $i$-th log, the standardised signal is

\begin{equation}
    x_i'[n]
    =
    \frac{x_i[n]-\mu_i}{\sigma_i},
    \label{eq:standardisation}
\end{equation}

\noindent where $\mu_i$ and $\sigma_i$ denote the sample mean and standard deviation, respectively. Following inverse transformation, the reconstructed signal is returned to its original measurement scale:

\begin{equation}
    \widetilde{x}_i[n]
    =
    \sigma_i\widetilde{x}_i'[n]+\mu_i.
    \label{eq:rescaling}
\end{equation}

The complete filtering procedure is summarised in Algorithm~\ref{alg:fft}. Each log is processed independently, using its corresponding filtering configuration. The algorithm separates the Fourier transformation, spectral modification and signal reconstruction steps from the specification of the log-specific filtering criterion. This distinction is important for reproducibility because the numerical values assigned to the filtering configurations are meaningful only when their mathematical definitions and implementation are stated explicitly.

\begin{algorithm}[htbp!]
\caption{FFT-Based Denoising of Well-Log Signals}
\label{alg:fft}
\begin{algorithmic}[1]
    \Require Log dataset $D$ containing depth-indexed curves
    $x_i(z)$, $i=1,\ldots,M$, sampled at interval $\Delta z$
    \Require Log-specific filtering configurations $\theta_i$
    \Ensure Filtered log curves $\widetilde{x}_i(z)$

    \For{each selected log curve $x_i(z)$ in $D$}
        \State Calculate the mean and standard deviation:
        $\mu_i \gets \operatorname{mean}(x_i)$,
        $\sigma_i \gets \operatorname{std}(x_i)$
        \State Standardise the signal:
        $x_i' \gets (x_i-\mu_i)/\sigma_i$
        \State Compute the Fourier transform:
        $X_i[k] \gets \operatorname{FFT}(x_i')$
        \State Construct the spatial frequency axis
        $f_k$ using Eq.~\eqref{eq:frequency_axis}
        \State Determine the spectral filtering function
        $H_i[k;\theta_i]$ using the specified criterion
        \State Modify the Fourier coefficients:
        $\widetilde{X}_i[k] \gets H_i[k;\theta_i]X_i[k]$
        \State Reconstruct the filtered signal:
        $\widetilde{x}_i' \gets
        \operatorname{IFFT}(\widetilde{X}_i[k])$
        \State Rescale the reconstructed signal:
        $\widetilde{x}_i \gets
        \sigma_i\widetilde{x}_i'+\mu_i$
    \EndFor

    \State \Return
    $\{\widetilde{x}_1(z),\ldots,\widetilde{x}_M(z)\}$
\end{algorithmic}
\end{algorithm}

The filtering configurations are specified separately for each log to accommodate differences in their spectral characteristics and measurement responses. They represent the conditions under which the individual log responses are processed and should not be interpreted as universally optimal thresholds. Their influence on the reconstructed signals must therefore be considered when assessing the denoising results and their subsequent geological interpretation.

An important consideration is the distinction between frequency selection and spectral-amplitude thresholding. A frequency cutoff determines which Fourier coefficients are retained according to their positions on the frequency axis, whereas an amplitude threshold selects coefficients according to their spectral magnitudes. These operations are mathematically distinct and can produce different reconstructed signals. The filtering procedure is therefore interpreted according to the spectral criterion applied during implementation, rather than treating frequency and amplitude thresholds as interchangeable parameters.

Finally, the filtering procedure does not assume that all high-frequency components are non-geological. Although attenuation of short-wavelength fluctuations may improve the visibility of broader depth-dependent petrophysical trends, genuine thin beds, sharp contacts and other local geological variations may also contribute to the high-frequency spectrum. The reconstructed logs are therefore evaluated not only in terms of their smoothness but also through their depth-dependent responses, multivariate petrophysical relationships and subsequent latent-space clustering. These complementary analyses allow us to examine whether filtering produces more coherent log patterns and interpretable cluster organisation. However, they do not establish that every attenuated component represents noise or that all geological boundaries have been preserved. Independent geological information, such as core descriptions, borehole image logs or verified formation tops, would be required to establish this independently.

\subsection{Synthetic benchmarking}
\label{subsec:synthetic_benchmark}

\begin{figure*} %[htbp!]
    \centering    
    \includegraphics[width=\linewidth]{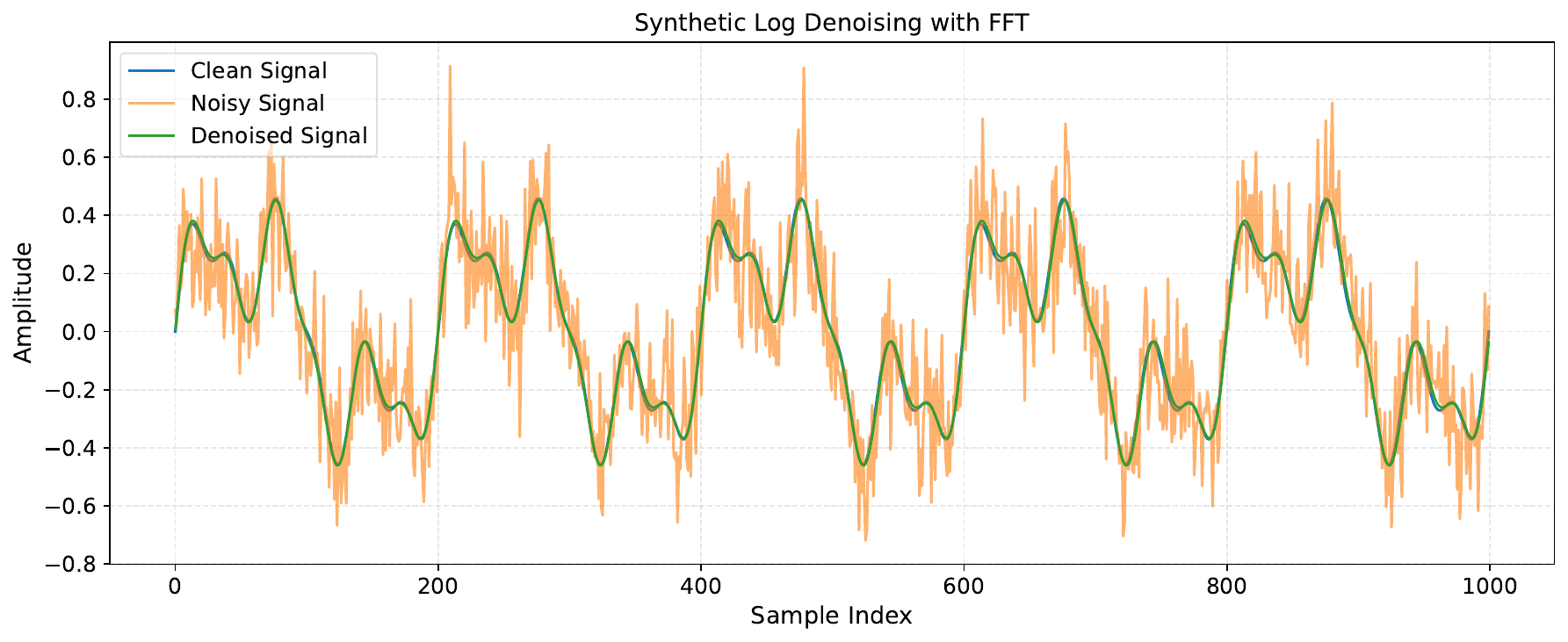} 
    \caption{Comparison of the clean, noisy, and denoised signals for the synthetic benchmark test. The FFT filter effectively attenuates the added Gaussian noise, recovering the underlying waveform structure.}
    \label{fig:synthetic_fft}
\end{figure*}

A synthetic benchmarking experiment was conducted to establish the denoising capability and verify the numerical behaviour of the FFT-based algorithm under controlled conditions. This experiment addresses an important difficulty in evaluating denoising methods using actual well-log measurements: the underlying formation response is not directly observable independently of measurement disturbances. Consequently, the synthetic framework provides a means of assessing the filtering procedure against a known reference, allowing its ability to suppress introduced noise while recovering the underlying signal to be examined directly. The purpose is methodological validation of the proposed filtering procedure rather than geological interpretation.

The synthetic signal was constructed to emulate smoothly varying petrophysical responses typically encountered in well logs by superposing multiple low-frequency sinusoidal components. The resulting continuous signal exhibits gradual amplitude variations representative of broad lithological or porosity trends with depth. To introduce controlled acquisition-related disturbances, additive Gaussian noise was superimposed on the clean signal. This produced a noise-contaminated response containing stochastic fluctuations that represent an idealised approximation of the high-frequency disturbances encountered in borehole logging environments \citep{liang2018noise, sacchi1996estimation, zhang2018multicomponent}. The construction therefore provides two signals with distinct roles: the noise-contaminated measurement, which is supplied to the denoising algorithm, and the original noise-free signal, which serves as the reference for evaluating the reconstruction.

The noisy synthetic signal was processed using the same FFT-based denoising workflow adopted for the field well logs. Spectral amplitude thresholding was applied in the Fourier domain to attenuate low-energy, high-frequency components, after which the inverse Fourier transform was used to reconstruct the signal in the depth domain. No parameter optimisation was undertaken, since the objective was to examine the expected numerical behaviour of the filtering procedure under a prescribed noise condition rather than to identify an optimised configuration for the synthetic example.

The reconstructed signal was evaluated against the original noise-free reference using the root mean square error (RMSE) and signal-to-noise ratio (SNR), which are established measures for assessing signal reconstruction and denoising performance in geophysical and signal-processing applications \citep{li2020automated, yilmaz2001seismic, mallat1999wavelet}. Following FFT filtering, the SNR increased from approximately $5.1$~dB in the noise-contaminated signal to $26.3$~dB in the reconstructed signal, while the RMSE relative to the clean reference was $1.28\times10^{-2}$. These results demonstrate that the filtering procedure substantially reduces the introduced noise while maintaining close agreement with the underlying signal. In particular, the reconstruction preserves the dominant low-frequency structure responsible for the broad depth-dependent variations, despite the attenuation of the superimposed high-frequency disturbances.

Figure~\ref{fig:synthetic_fft} compares the original noise-free signal, its noise-contaminated counterpart and the FFT-reconstructed signal. The close correspondence between the clean and reconstructed curves provides a visual assessment of signal recovery, complementing the quantitative RMSE and SNR results. Taken together, the synthetic results demonstrate that the algorithm can recover the prescribed underlying signal from a noise-contaminated observation under the controlled conditions considered. This provides the basis for its subsequent application to measured well-log data, where the same direct comparison with a known noise-free reference is not possible.

\subsection{Correlation analysis}
Let $\mathbf{X} = [x_1, x_2, \dots, x_p] \in \mathbb{R}^{n \times p}$ denote the multivariate well log dataset comprising $n$ depth samples and $p$ geophysical variables.
The statistical dependency structure among the variables was evaluated through pairwise rank-based correlation using the Spearman's rank correlation coefficient.
For any two variables $x_i$ and $x_j$, the Spearman correlation $\rho_{ij}$ is computed as:

\begin{equation} \label{eq:spearman}
\rho_{ij} = 1 - \frac{6 \sum_{k=1}^{n} (R_{ik} - R_{jk})^2}{n(n^2 - 1)},
\end{equation}

\noindent where $R_{ik}$ and $R_{jk}$ denote the ranks of the $k$-th sample in variables $x_i$ and $x_j$, respectively.

To test the statistical significance of $\rho_{ij}$, we computed a two-sided $p$-value under the null hypothesis $H_0: \rho_{ij} = 0$, using the test statistic:

\begin{equation} \label{eq:ttest}
t = \rho_{ij} \sqrt{\frac{n-2}{1 - \rho_{ij}^2}},
\end{equation}

\noindent which approximately follows a $t$-distribution with $n-2$ degrees of freedom under $H_0$. A significance threshold of $\alpha = 0.05$ was adopted. Correlation matrices were visualised with annotated significance markers. This analysis was performed for both raw and FFT-denoised logs to evaluate the preservation or distortion of inter-log relationships post-denoising.
This correlation analysis served two primary purposes: 
\begin{enumerate}[label=\roman*)]
\item to identify and potentially exclude highly collinear variables prior to dimensionality reduction, and 
\item to evaluate the coherence and robustness of signal structures in the denoised data.
\end{enumerate}
%%%

\subsection{Autoencoder-based dimensionality reduction} \label{subsec:reserv}

To obtain compact, non-linear representations of the multivariate well log data, a one-dimensional convolutional autoencoder (CAE) was employed for dimensionality reduction. The purpose of this step is to compress correlated log responses into a lower-dimensional latent space while preserving dominant signal structures and reducing redundancy across variables. This compressed representation is subsequently used for upstream unsupervised analyses. Unlike linear techniques such as principal component analysis, convolutional autoencoders are capable of modelling non-linear dependencies and local feature interactions that commonly arise in petrophysical measurements.

\begin{figure*} %[htbp!]
    \centering    
    \includegraphics[width=\textwidth, height=0.9\textheight, keepaspectratio]{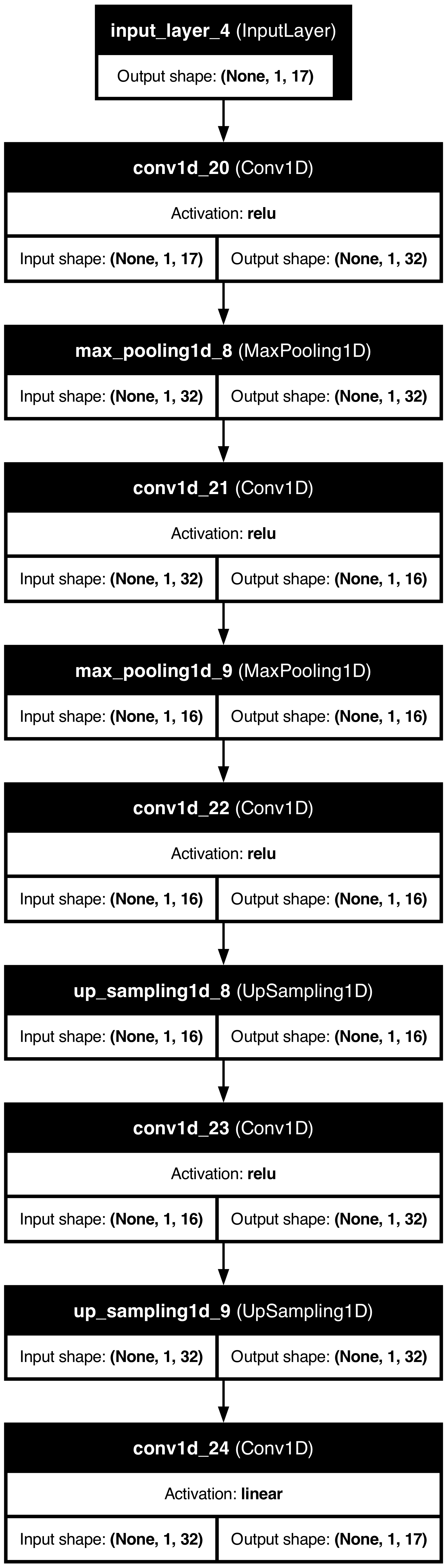}
    \caption{Architecture of the one-dimensional convolutional autoencoder used for dimensionality reduction of the denoised well log data. The encoder consists of stacked Conv1D layers with ReLU activation and max-pooling operations that progressively compress the input feature space into a low-dimensional bottleneck representation. The decoder mirrors this structure using upsampling and convolutional layers to reconstruct the original input.}
    \label{fig:autoencoder_architecture}
\end{figure*}

Figure~\ref{fig:autoencoder_architecture} illustrates the complete encoder--decoder structure adopted in this study and situates the autoencoder within the methodological workflow following FFT-based denoising.

\subsubsection{Autoencoder architecture}

Let $\mathbf{X} \in \mathbb{R}^{n \times p}$ denote the denoised well-log data matrix, where $n$ is the number of depth samples and $p$ is the number of log variables. Each depth sample is represented by a feature vector $\mathbf{x} \in \mathbb{R}^{p}$. The autoencoder learns a parameterised mapping $f_{\theta}: \mathbb{R}^{p} \rightarrow \mathbb{R}^{p}$, where $\theta$ denotes the set of trainable parameters.

The encoder transforms the input vector $\mathbf{x}$ into a lower-dimensional latent representation $\mathbf{z} \in \mathbb{R}^{d}$, with $d < p$, through successive convolutional and pooling operations. The first encoding stage computes an intermediate representation $\mathbf{h}_1$ by applying a one-dimensional convolution followed by a rectified linear unit (ReLU) activation:

\begin{equation}
\label{eq:enc1}
\mathbf{h}_1 = \phi(\mathbf{x} * \mathbf{W}_1 + \mathbf{b}_1),
\end{equation}

\noindent where $\ast$ denotes the one-dimensional convolution operator, $\phi(\cdot)$ is the ReLU activation function, and $\mathbf{W}_1$ and $\mathbf{b}_1$ represent the convolutional filter weights and bias vector, respectively. The second encoding stage further processes $\mathbf{h}_1$ through an additional convolution and max-pooling operation to aggregate local features and reduce dimensionality:

\begin{equation}
\label{eq:enc2}
\mathbf{h}_2 = \mathrm{MaxPool}\!\left( \phi(\mathbf{h}_1 * \mathbf{W}_2 + \mathbf{b}_2) \right).
\end{equation}

The resulting pooled feature map constitutes the bottleneck representation and is denoted by $\mathbf{z}$:

\begin{equation}
\label{eq:enc3}
\mathbf{z} = \mathbf{h}_2.
\end{equation}

This latent representation provides a compressed embedding of the multivariate well-log responses at each depth sample, retaining dominant patterns shared across the correlated measurements while reducing the dimensionality of the input space. The resulting representations provide the input to the subsequent unsupervised clustering analysis.

Reconstruction of the original input from the bottleneck representation is performed by the decoder. The latent vector $\mathbf{z}$ is first expanded through an upsampling operation and transformed using a convolutional layer to obtain an intermediate representation $\mathbf{h}_3$:

\begin{equation}
\label{eq:dec1}
\mathbf{h}_3 = \phi\!\left( \mathrm{UpSample}(\mathbf{z}) * \mathbf{W}_3 + \mathbf{b}_3 \right).
\end{equation}

\noindent The reconstructed input $\hat{\mathbf{x}}$ is subsequently obtained through a final convolutional transformation:

\begin{equation}
\label{eq:dec2}
\hat{\mathbf{x}} = \phi(\mathbf{h}_3 * \mathbf{W}_4 + \mathbf{b}_4).
\end{equation}

The autoencoder parameters $\theta$ are optimised by minimising the mean squared reconstruction error between the original input and its reconstruction. The training objective is therefore expressed as

\begin{equation}
\label{eq:mse}
\mathcal{L}(\theta) = \frac{1}{n} \sum_{i=1}^{n} \left\| \hat{\mathbf{x}}_i - \mathbf{x}_i \right\|_2^2.
\end{equation}

To account for the sequential nature of the well-log measurements and avoid distributing neighbouring depth observations across the training and validation subsets, the 11,195 observations were ordered by measured depth and partitioned using a contiguous depth-block strategy. The initial 80\% of the depth interval, comprising 8,956 samples, was allocated to training, while the subsequent 20\%, comprising 2,239 samples, was reserved for validation. Feature standardisation was performed by fitting the scaling parameters exclusively to the training data, which were subsequently applied to the validation subset and the complete dataset. During optimisation, the validation loss was monitored independently of the training loss to assess convergence and guide model selection. Early stopping and adaptive learning-rate reduction were also employed based on the validation loss. Model training used the Adam optimiser with an initial learning rate of $0.001$, a batch size of 32 and a maximum of 50 epochs. Following training, the optimised encoder was applied to the complete Well C dataset to obtain the latent representations used in the subsequent unsupervised analyses.

In addition to the overall reconstruction objective, feature-wise reconstruction errors were computed to assess information preservation across individual log channels. The mean squared reconstruction error for the $j$-th log variable is defined as

\begin{equation}
\label{eq:feat_error}
e_j = \frac{1}{n} \sum_{i=1}^{n} \left( x_{ij} - \hat{x}_{ij} \right)^2,
\qquad j = 1, \ldots, p.
\end{equation}

\noindent Larger values of $e_j$ indicate greater reconstruction errors for the corresponding log variable, whereas smaller values indicate closer agreement between the original and reconstructed measurements. This analysis provides a feature-level diagnostic of the information retained by the compressed representation and is used for methodological assessment rather than direct geological interpretation.

\subsection{Latent-space representation and clustering}
\label{subsec:latent_clustering}

To examine the structure of the learned low-dimensional representations prior to clustering, the bottleneck features obtained from the convolutional autoencoder were projected into a two-dimensional space using Uniform Manifold Approximation and Projection (UMAP). UMAP is a non-linear dimensionality reduction technique designed to preserve local neighbourhood relationships and broader manifold structure, making it suitable for visualising complex embeddings derived from neural networks \citep{mcinnes2018umap}. The resulting embeddings were visualised using multiple colour mappings, with points coloured by depth, per-sample reconstruction error and provisional cluster assignments. These complementary representations provide an exploratory assessment of depth continuity, embedding compactness and the organisation of the learned latent space, without invoking geological interpretation.

Unsupervised clustering was subsequently performed on the autoencoder bottleneck representations rather than on the original well-log variables or the two-dimensional UMAP projections. This ensures that clustering is based on the dominant non-linear signal structures extracted during representation learning, while reducing the influence of measurement noise, scale disparities and multicollinearity inherent in the original feature space.

Let $\mathbf{Z} \in \mathbb{R}^{n \times d}$ denote the matrix of bottleneck representations, where $n$ is the number of depth samples and $d$ is the latent dimensionality. Clustering was performed using the KMeans algorithm, which partitions $\mathbf{Z}$ into $k$ disjoint clusters by minimising the within-cluster sum of squared Euclidean distances between samples and their corresponding cluster centroids \citep{xing2025k, jain2010data, mcqueen1967some}. For a fixed value of $k$, KMeans alternates between assigning samples to their nearest centroids and updating centroid locations until convergence.

The selection of an appropriate number of clusters was treated as a separate optimisation step prior to final clustering. Candidate values of $k$ were evaluated using two complementary criteria. First, the elbow method was applied by examining the within-cluster inertia as a function of $k$, with particular attention to the point beyond which additional clusters produce diminishing reductions in intra-cluster variance. Second, silhouette analysis was used to assess the balance between intra-cluster cohesion and inter-cluster separation. The silhouette coefficient quantifies, for each sample, the relative difference between its average distance to observations within the same cluster and its average distance to observations in the nearest neighbouring cluster, providing an assessment of clustering quality \citep{dudek2019silhouette, rousseeuw1987silhouettes}.

The final number of clusters was determined by jointly considering the elbow location and the stability or local maxima of the silhouette scores across the candidate range. Following this selection, KMeans was re-applied to the latent representations using the selected cluster number to obtain the final assignments for each depth sample. The resulting clusters represent data-driven groupings in latent feature space, with their geological interpretation and stratigraphic contextualisation deferred to the Results section.

Algorithm~\ref{alg:kmeans_latent} summarises the complete procedure, linking latent representation extraction, cluster-number selection and final cluster assignment.

\begin{algorithm}
\caption{Latent-Space KMeans Clustering with Cluster Number Selection}
\label{alg:kmeans_latent}
\begin{algorithmic}[1]
\Require Bottleneck representations $\mathbf{Z} \in \mathbb{R}^{n \times d}$; candidate cluster set $\mathcal{K} = \{k_{\min}, \ldots, k_{\max}\}$
\Ensure Final cluster labels $\boldsymbol{\ell} \in \{1, \ldots, k^\ast\}^n$

\State Initialise empty lists $\mathcal{I}$ (within-cluster inertia) and $\mathcal{S}$ (silhouette scores)

\For{each $k \in \mathcal{K}$}
    \State Apply KMeans clustering with $k$ clusters to $\mathbf{Z}$
    \State Compute within-cluster inertia $I_k$
    \State Compute mean silhouette score $S_k$
    \State Append $I_k$ to $\mathcal{I}$ and $S_k$ to $\mathcal{S}$
\EndFor

\State Identify optimal cluster number $k^\ast$ by jointly assessing:
\State \quad (i) the elbow point in the inertia curve $\mathcal{I}$, and
\State \quad (ii) stable or locally maximal values in the silhouette scores $\mathcal{S}$

\State Apply KMeans clustering with $k^\ast$ clusters to $\mathbf{Z}$
\State Assign final cluster labels $\boldsymbol{\ell}$

\Return $\boldsymbol{\ell}$
\end{algorithmic}
\end{algorithm}

\section{Results and Discussion}
\label{sec:RnD}

\subsection{FFT denoising performance on field well logs}
\label{subsec:field_logs}

\begin{figure*}[htbp!]
    \centering
    \includegraphics[width=0.8\linewidth]{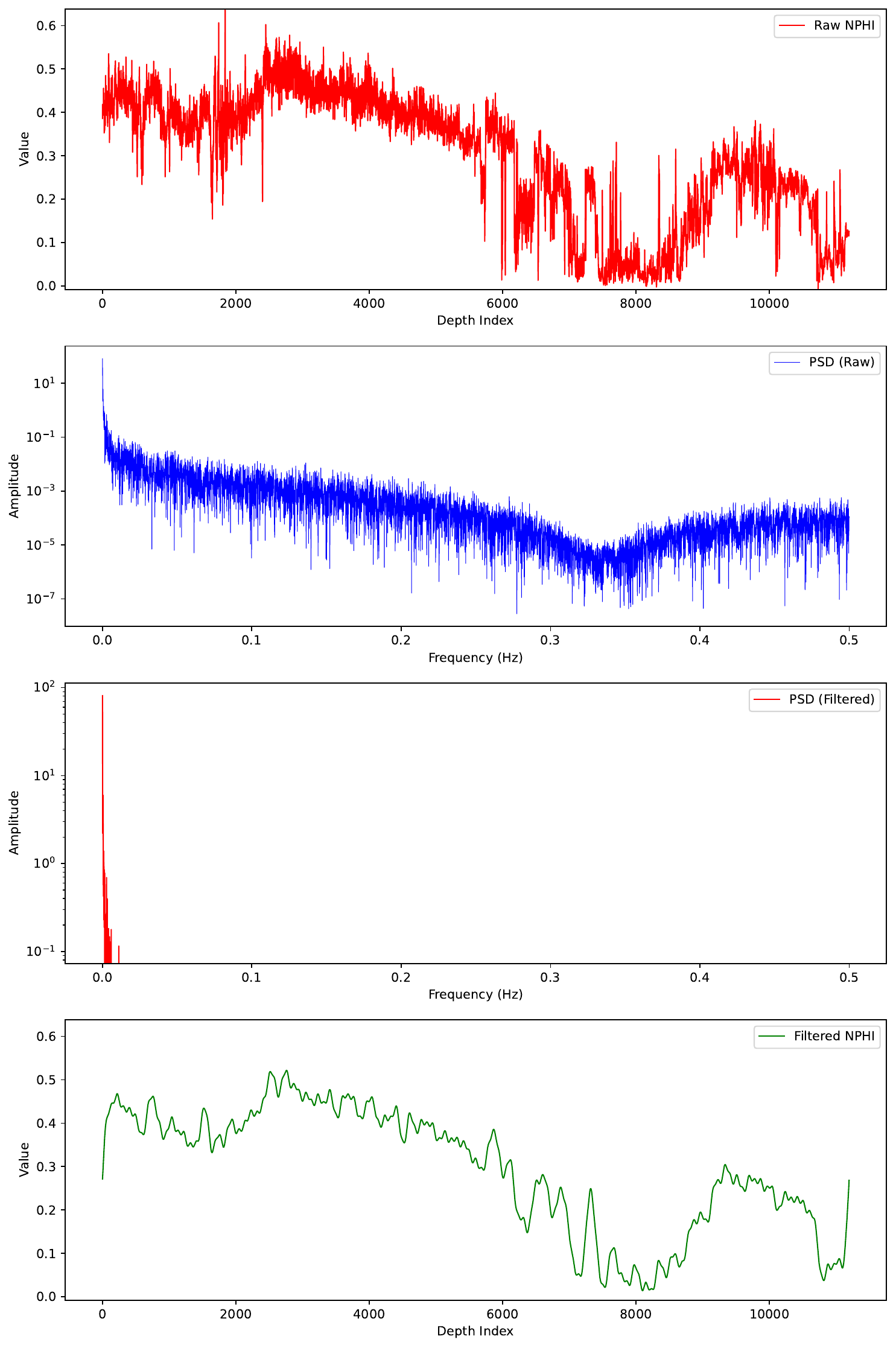}
    \caption{FFT-based denoising of the neutron porosity (NPHI) log from Well C, Offshore Keta Basin. The top panel displays the raw NPHI signal. The second and third panels show the power spectral density (PSD) of the raw and filtered signals, respectively, illustrating the attenuation of spectral components beyond the applied $0.1$ threshold. The final panel presents the reconstructed NPHI signal after inverse FFT, showing reduced short-wavelength fluctuations while retaining the broader depth-dependent variations.}
    \label{fig:fft_denoising_NPHI}
\end{figure*}

Figure~\ref{fig:fft_denoising_NPHI} illustrates the application of the FFT-based denoising procedure to the NPHI log from Well C, Offshore Keta Basin. The raw NPHI trace in the upper panel exhibits short-wavelength fluctuations superimposed on broader depth-dependent variations. These fluctuations may arise from several sources, including borehole conditions, tool--formation interactions and acquisition noise. However, genuine small-scale geological variability may also contribute to the observed signal, particularly where relatively thin beds or rapid formation transitions occur \citep{maslennikova2012spectral, serra2003well, rider1996geological}. The filtering objective is therefore to attenuate the selected high-frequency contributions while retaining the broader variations that characterise the measured petrophysical response.

The power spectral density (PSD) of the raw NPHI signal, shown in the second panel of Fig.~\ref{fig:fft_denoising_NPHI}, exhibits a concentration of energy at low frequencies, followed by a gradual decline towards higher frequencies. This distribution reflects the coexistence of broad-scale variations and shorter-wavelength components in the measured log. The latter cannot be attributed exclusively to measurement noise, since they may also contain formation-related information and variations occurring below the effective vertical resolution of the logging tool \citep{bourges2012practical, chopra2005seismic}. The spectral representation therefore provides a basis for identifying and attenuating selected frequency contributions, rather than an unambiguous separation of geological signal from noise.

Application of the FFT filter using a normalised frequency threshold of $0.1$ attenuates spectral energy beyond the selected cutoff, as illustrated in the third panel of Fig.~\ref{fig:fft_denoising_NPHI}. The filtered PSD retains the dominant low-frequency components while exhibiting reduced contributions beyond the applied threshold. In the reconstructed NPHI trace, the principal depth-dependent trends and broad inflection patterns remain recognisable, whereas the short-wavelength oscillations are less pronounced. This indicates that the filtering procedure modifies the frequency composition of the measured signal without eliminating its dominant broad-scale structure. Nevertheless, the attenuated components may include genuine geological variations, and the filtered output should therefore be understood as a frequency-conditioned reconstruction rather than an exact separation of noise from formation response.

\begin{table*}[htbp]
\centering
\caption{Denoising performance metrics across petrophysical logs}
\label{tab:denoising_results}
\begin{tabular}{l
                S[table-format=5.4]
                S[table-format=2.4]
                S[table-format=2.4]
                S[table-format=2.4]
                S[table-format=2.4]
                }
\toprule
Log & {Threshold} & {RMSE} & {SNR\textsubscript{before} (dB)} & {SNR\textsubscript{after} (dB)} & {SNR\textsubscript{gain} (dB)} \\
\midrule
DT       & 1000.0000 & 5.3810 & 12.4724 & 25.5001 & 13.0277 \\
NPHI     &    0.1000 & 0.0442 &  7.0037 & 17.4390 & 10.4353 \\
RHOZ     &    0.1000 & 0.0449 & 26.3734 & 34.7132 &  8.3398 \\
POTA     &    0.0001 & 0.0021 &  8.8457 & 16.4155 &  7.5698 \\
THOR     &  100.0000 & 1.0840 &  8.9150 & 15.0715 &  6.1565 \\
GR       & 10000.0000 & 10.9567 &  9.3611 & 14.4756 &  5.1146 \\
AHT30    & 1000.0000 & 4.1354 &  1.6732 &  6.3826 &  4.7094 \\
HCAL     &   10.0000 & 0.3713 & 26.3382 & 30.3785 &  4.0403 \\
AHT90    & 1000.0000 & 3.2474 &  2.0984 &  5.7934 &  3.6950 \\
AHT60    & 1000.0000 & 4.2745 &  1.7548 &  5.3361 &  3.5813 \\
PEFZ     &   10.0000 & 0.3060 & 17.1500 & 20.5576 &  3.4076 \\
URAN     &   10.0000 & 0.4038 &  5.0193 &  8.1243 &  3.1050 \\
AHT20    & 10000.0000 & 13.2610 &  0.6535 &  2.3501 &  1.6966 \\
AHT10    & 10000.0000 & 23.3203 &  0.3729 &  1.9487 &  1.5758 \\
\bottomrule
\end{tabular}

\vspace{0.2cm}
\small
\textbf{Legend:}
RMSE = Root Mean Square Error,
SNR = Signal-to-Noise Ratio,
dB = decibels
\end{table*}

Similar filtering behaviour was observed in the other analysed petrophysical logs, including DT, RHOZ and GR, although the magnitude of the response differed across variables. Table~\ref{tab:denoising_results} summarises the corresponding RMSE and SNR estimates. The RMSE values quantify the pointwise differences between each original measured log and its filtered reconstruction. They consequently provide a measure of the magnitude of the modification introduced by filtering for each variable. Their absolute magnitudes should be interpreted in relation to the measurement scale and units of the corresponding log, rather than used directly to rank denoising performance across variables with different physical units.

The reported SNR values provide an additional quantitative description of the filtering response. Across the logging suite, the SNR gains are positive but vary considerably, ranging from approximately $1.6$ to $13.0$~dB. DT exhibits the largest reported gain, at $13.03$~dB, followed by NPHI at $10.44$~dB and RHOZ at $8.34$~dB. POTA and THOR show gains of approximately $7.57$ and $6.16$~dB, respectively, while GR records a gain of $5.11$~dB. These differences indicate that the response to frequency-domain filtering is dependent on the spectral characteristics and measurement properties of the individual logs. The observed gains should therefore be interpreted as quantitative indicators associated with the adopted filtering operation, rather than as evidence that all attenuated components are exclusively noise.

The attenuation-based measurements (AHT10--AHT90) generally exhibit smaller reported SNR gains than the principal porosity, density and sonic measurements. Their gains range from approximately $1.58$ to $4.71$~dB, with AHT30 showing the largest response within this group and AHT10 the smallest. This variation suggests that the filtering procedure modifies the attenuation logs to a more limited extent under the configurations adopted. Differences in signal amplitude, spectral distribution and acquisition characteristics may contribute to this behaviour. The results consequently demonstrate that the effect of FFT filtering is measurement-dependent, rather than uniform across the logging suite.

Overall, the field-data results indicate that FFT filtering measurably alters the recorded well-log signals without obscuring their dominant variations with depth. The RMSE values quantify the differences between the original and filtered measurements, while the reported SNR estimates offer a complementary view of the filtering response. Both metrics are considered together with the spectral distributions and reconstructed log profiles. This context matters because a decrease in high-frequency energy alone does not demonstrate that every component removed by the filter was noise. The subsequent analyses therefore assess whether filtering affects the multivariate relationships, the latent-space representation, and the vertical organisation of the resulting clusters.

\subsection{Correlation structure after denoising}
\label{subsec:correl}

\begin{figure*}[p]
    \centering
    \includegraphics[width=\textwidth]{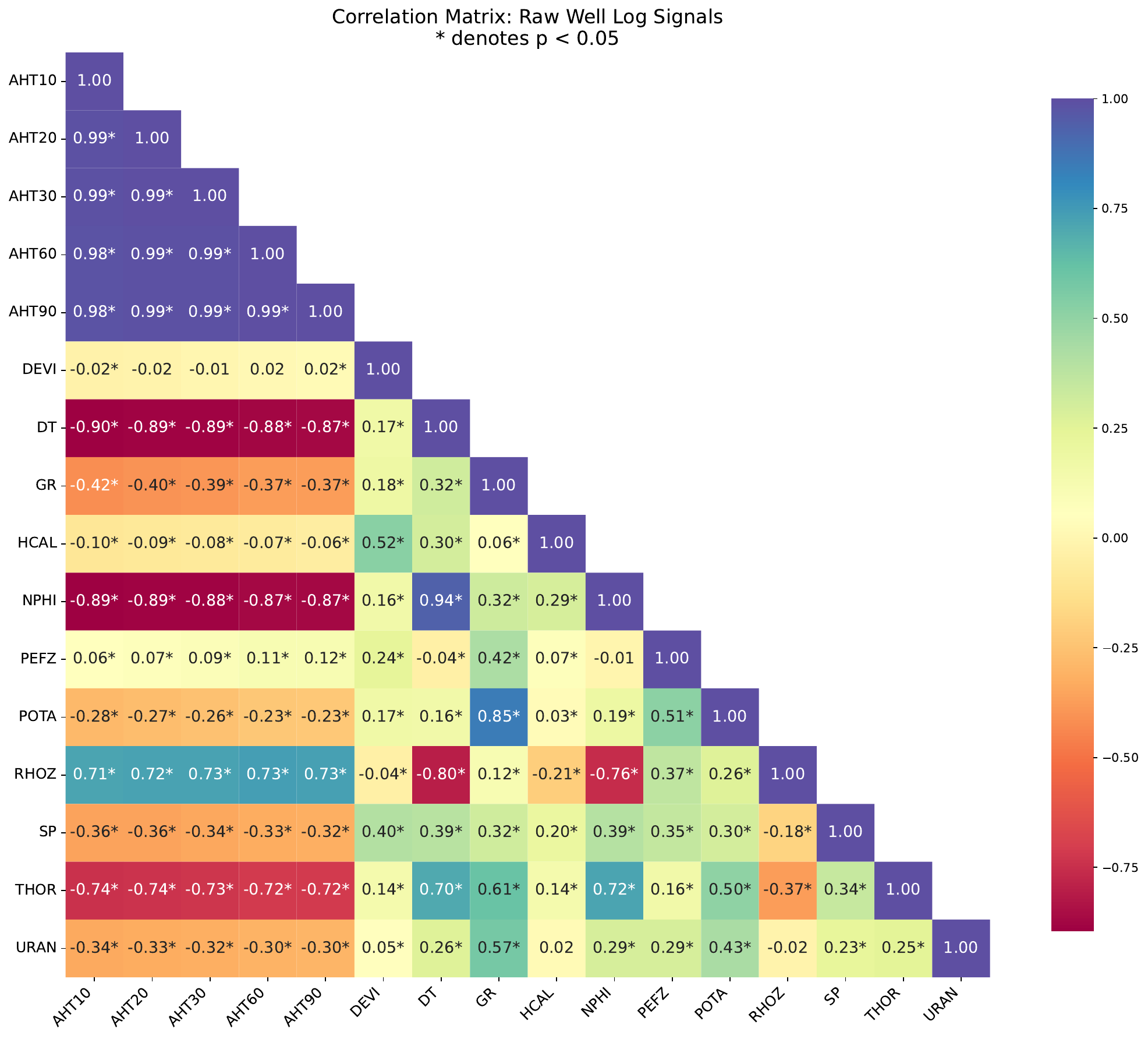}
    \caption{Spearman rank correlation matrix of the raw well-log measurements, illustrating the original pairwise associations among the logging variables. The annotated coefficients indicate the magnitude and direction of each correlation, with asterisks marking statistically significant associations at the $5\%$ level ($p < 0.05$).}
    \label{fig:corr-analysis_raw}
\end{figure*}

\begin{figure*}[p]
    \centering
    \includegraphics[width=\textwidth]{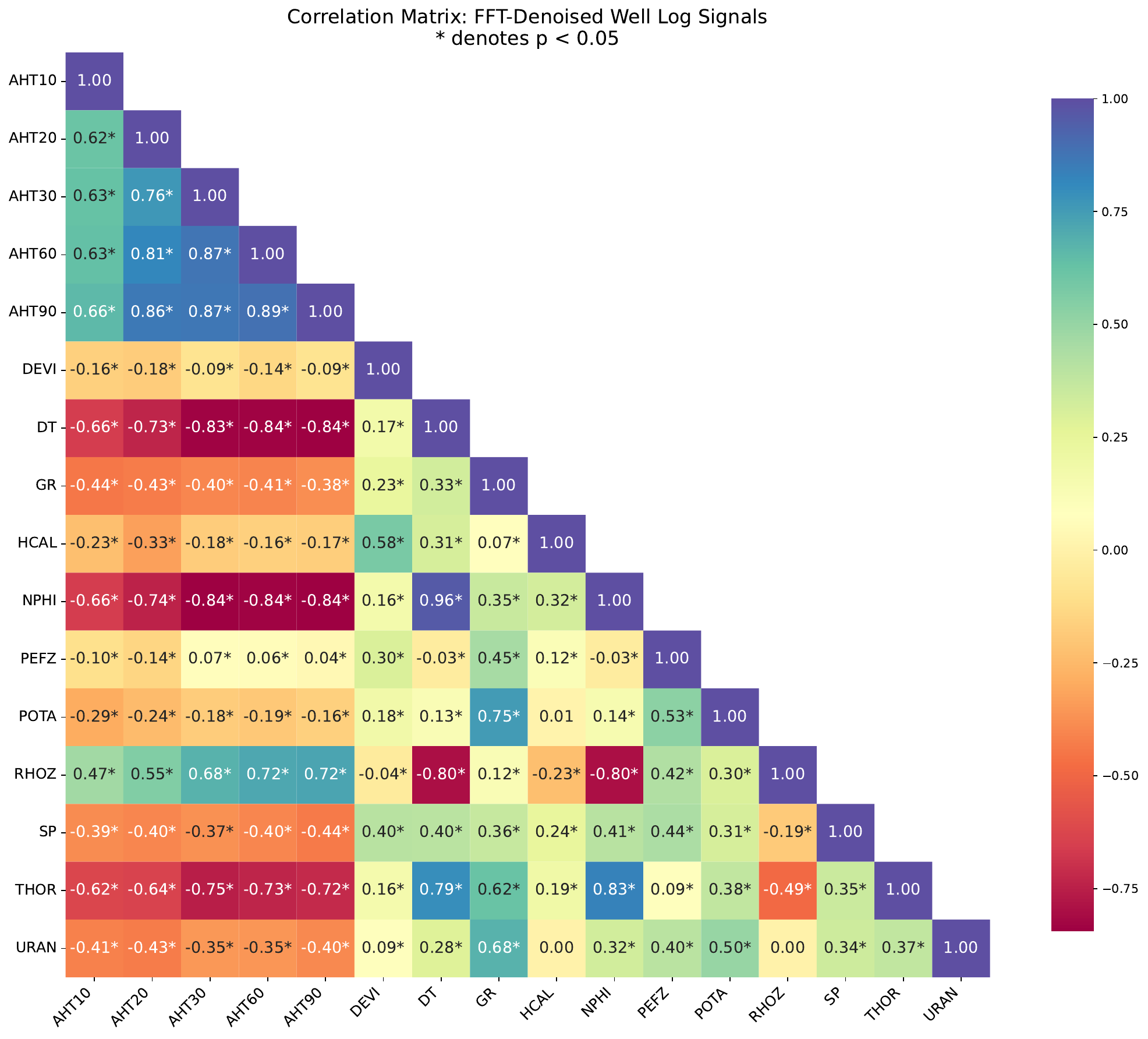}
    \caption{Spearman rank correlation matrix obtained after FFT-based denoising, showing the resulting correlation structure and changes in pairwise associations relative to the raw measurements. Statistical significance is indicated by asterisks at the $5\%$ level ($p < 0.05$).}
    \label{fig:corr-analysis_denoised}
\end{figure*}

Figures~\ref{fig:corr-analysis_raw} and~\ref{fig:corr-analysis_denoised} compare the Spearman rank correlation matrices obtained from the raw and FFT-denoised well-log datasets, respectively. Spearman's rank correlation coefficient measures monotonic associations and does not require the variables to follow Gaussian distributions. This makes it suitable for examining relationships among petrophysical measurements that may exhibit skewness, non-linearity and outlying observations \citep{smeeton2025applied, conover1999practical}.

In the raw dataset (Fig.~\ref{fig:corr-analysis_raw}), several groups of strongly correlated variables are evident. The attenuation-based time-gate logs (AHT10--AHT90), in particular, exhibit pronounced positive intercorrelations, with coefficients frequently exceeding $0.8$ in magnitude. Such associations are consistent with the related measurement characteristics of these channels and their overlapping investigation volumes. However, the observed correlations may also contain contributions from shared measurement effects and acquisition-related variability.

Strong negative associations are also observed between selected attenuation logs and porosity- or density-related variables. These relationships indicate substantial dependence among some of the original measurements, although correlation alone does not establish whether the associations are primarily geological or measurement-driven.

Following FFT-based denoising (Fig.~\ref{fig:corr-analysis_denoised}), the correlation structure becomes more differentiated. Several strong associations observed in the raw dataset are attenuated, particularly among the AHT measurements, where some of the previously high correlation coefficients are reduced. At the same time, associations among other log groups remain evident. The resulting matrix therefore indicates that filtering changes the relative strength of dependencies among the measured variables rather than eliminating their overall correlation structure.

Relationships involving porosity-, density- and velocity-related measurements remain apparent after denoising. In particular, associations among NPHI, RHOZ and DT are retained, suggesting that the filtering procedure does not remove all multivariate relationships that may be relevant to petrophysical interpretation. The persistence of these associations is important because subsequent dimensionality reduction and clustering depend on the joint structure of the input variables.

The comparison between the two matrices indicates that FFT-based filtering modifies the correlation structure of the well-log dataset, with the most noticeable changes occurring among measurements that were strongly correlated in the raw data. The reduction in some high correlation coefficients may lessen the influence of redundant relationships in subsequent multivariate analyses. Nevertheless, changes in correlation should not be interpreted as direct evidence of noise removal or improved geological validity, since filtering itself can alter pairwise statistical dependencies. The correlation results are therefore considered alongside the reconstruction and clustering analyses presented below.

\subsection{Latent structure and feature importance}
\label{sec:latent_struct}

\begin{figure*}[htbp!]
    \centering
    \includegraphics[width=\linewidth]{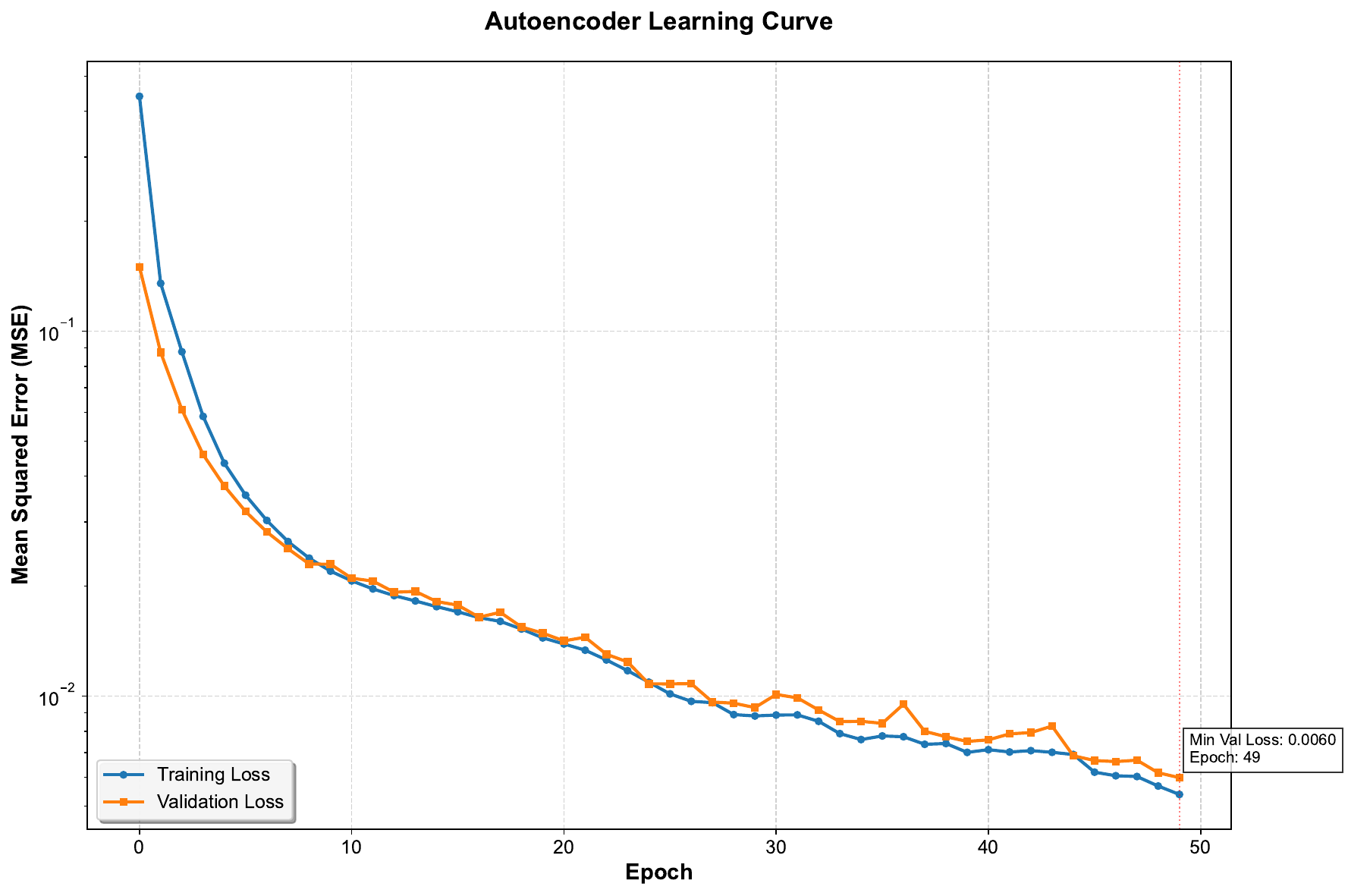}
    \caption{Training and validation loss curves for the convolutional autoencoder. Both curves exhibit a consistent decrease with limited divergence, indicating stable optimisation. The minimum validation loss occurs at epoch $49$, with a value of $0.0060$.}
    \label{fig:autoencoder_learning_curve}
\end{figure*}

The learning behaviour of the convolutional autoencoder is summarised in Fig.~\ref{fig:autoencoder_learning_curve}, which presents the training and validation losses over $50$ epochs. Both curves decrease progressively and converge without pronounced oscillations or late-stage divergence. The minimum validation loss of \(3.7 \times 10^{-3}\) is attained at epoch 46, after which further reductions are marginal. The close correspondence between the training and validation curves indicates that the optimisation process is stable and provides no clear evidence of substantial divergence between the training and validation errors.

The convergence pattern provides an initial assessment of the model's training behaviour. However, the similarity of the two loss curves alone does not establish geological generalisation. Reconstruction performance and the organisation of the learned representations are therefore examined using the feature-level errors and latent-space analyses that follow.

\begin{figure*}[htbp!]
    \centering
    \includegraphics[width=\linewidth]{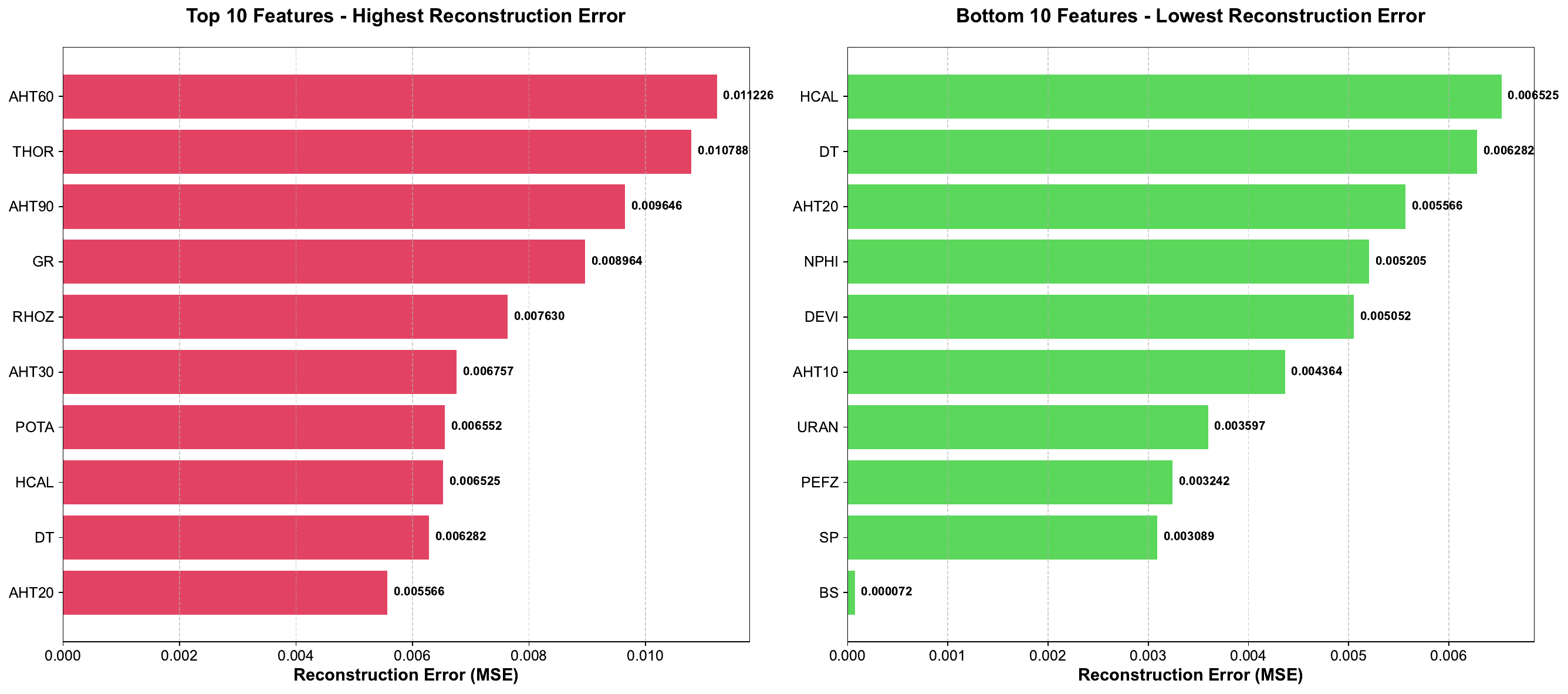}
    \caption{Reconstruction error ranking for individual well logs. The left panel shows the ten logs with the highest reconstruction errors, while the right panel displays the ten best-reconstructed logs. Higher errors indicate that the corresponding variables are less accurately represented by the compressed latent space under the adopted autoencoder configuration.}
    \label{fig:feature_reconstruction_errors}
\end{figure*}

Figure~\ref{fig:feature_reconstruction_errors} presents the ranking of reconstruction errors computed for individual well logs, summarised as mean squared reconstruction error across the depth samples. The distribution of errors spans more than an order of magnitude, indicating that the autoencoder does not represent all input variables with the same degree of reconstruction accuracy.

The logs with the highest reconstruction errors include AHT20, AHT10 and GR-related variables, with mean errors exceeding the upper quartile of the error distribution. In contrast, DT, RHOZ and NPHI appear among the better-reconstructed variables, with errors below the median and comparatively narrower error distributions. These differences indicate that the learned representation captures some log responses more effectively than others.

The variation in reconstruction error may be related to differences in signal variability, amplitude and the complexity of the relationships among the input measurements. Logs with irregular or highly localised responses may be less readily represented by a compressed latent space than variables dominated by broader trends. Consequently, reconstruction error provides an indication of how well each variable is represented by the autoencoder, but should not be interpreted as a direct measure of geological importance or data quality.

\begin{figure*}[htbp!]
    \centering
    \includegraphics[width=\linewidth]{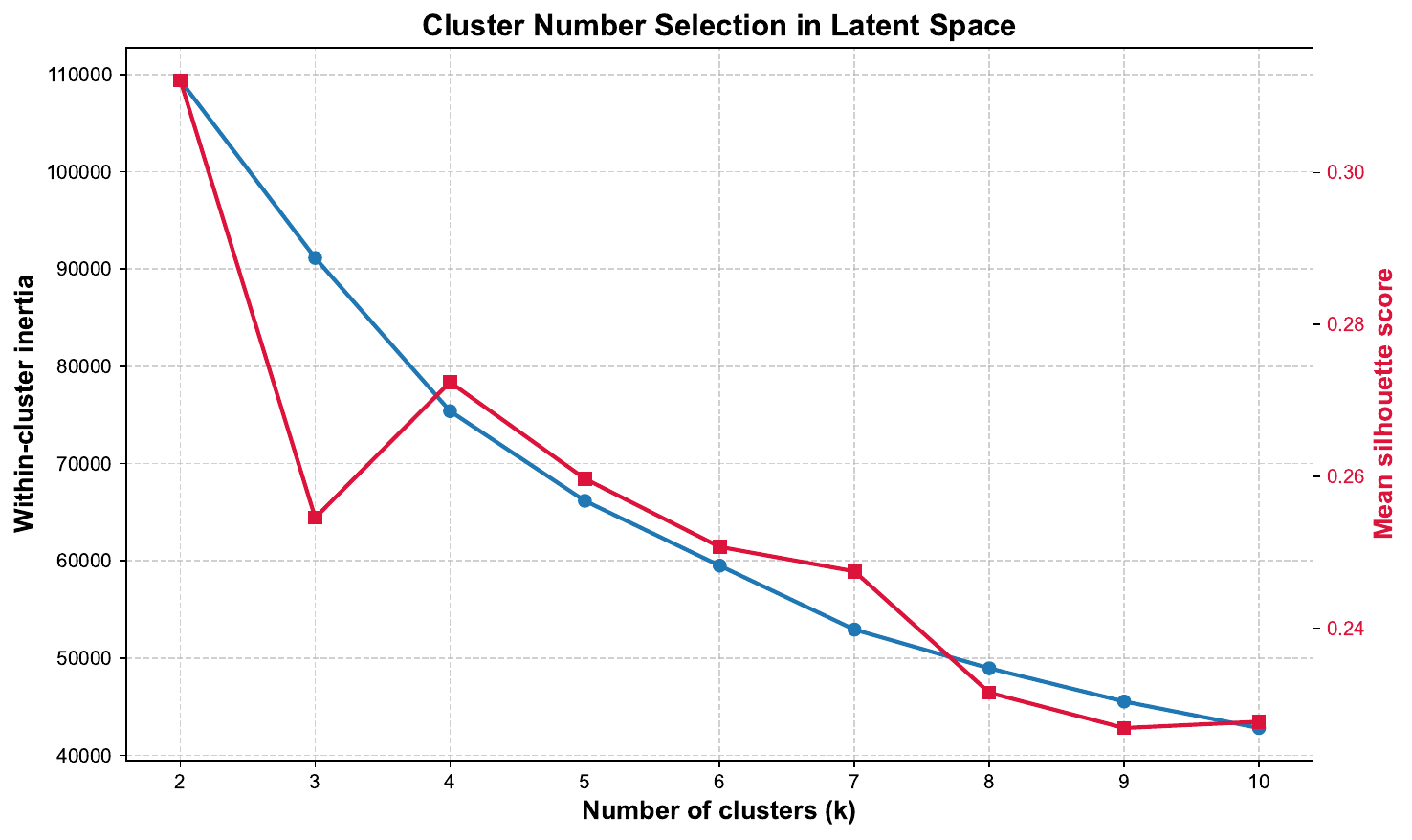}
    \caption{Elbow and silhouette diagnostics for latent-space clustering. The inertia curve exhibits a change in curvature between \(k = 5\) and \(k = 7\), while silhouette scores stabilise over the same range, motivating the selection of \(k = 6\) clusters.}
    \label{fig:kmeans_elbow_silhouette}
\end{figure*}

Cluster number selection in latent space is guided by the combined elbow and silhouette diagnostics shown in Fig.~\ref{fig:kmeans_elbow_silhouette}. The inertia curve exhibits a pronounced reduction for cluster counts up to \(k = 5\), followed by a more gradual decrease. Between \(k = 5\) and \(k = 7\), the curve becomes progressively flatter, indicating diminishing reductions in within-cluster inertia as additional clusters are introduced.

The silhouette scores provide a complementary assessment of cluster separation and cohesion. Although the global maximum occurs at a lower cluster count, the silhouette coefficient stabilises between \(k = 5\) and \(k = 7\), with variations of less than $0.02$ across this interval. Beyond \(k = 7\), the scores decline, suggesting that additional clusters do not provide a corresponding improvement in the separation of the resulting groups.

Considering both diagnostics, \(k = 6\) is selected as a compromise between within-cluster compactness and separation. This choice provides a moderate partition of the latent representation without introducing an unnecessarily large number of clusters. The selected value is subsequently retained for the comparison between raw and FFT-denoised well-log inputs.

\begin{figure*}[htbp!]
    \centering
    \includegraphics[width=\linewidth]{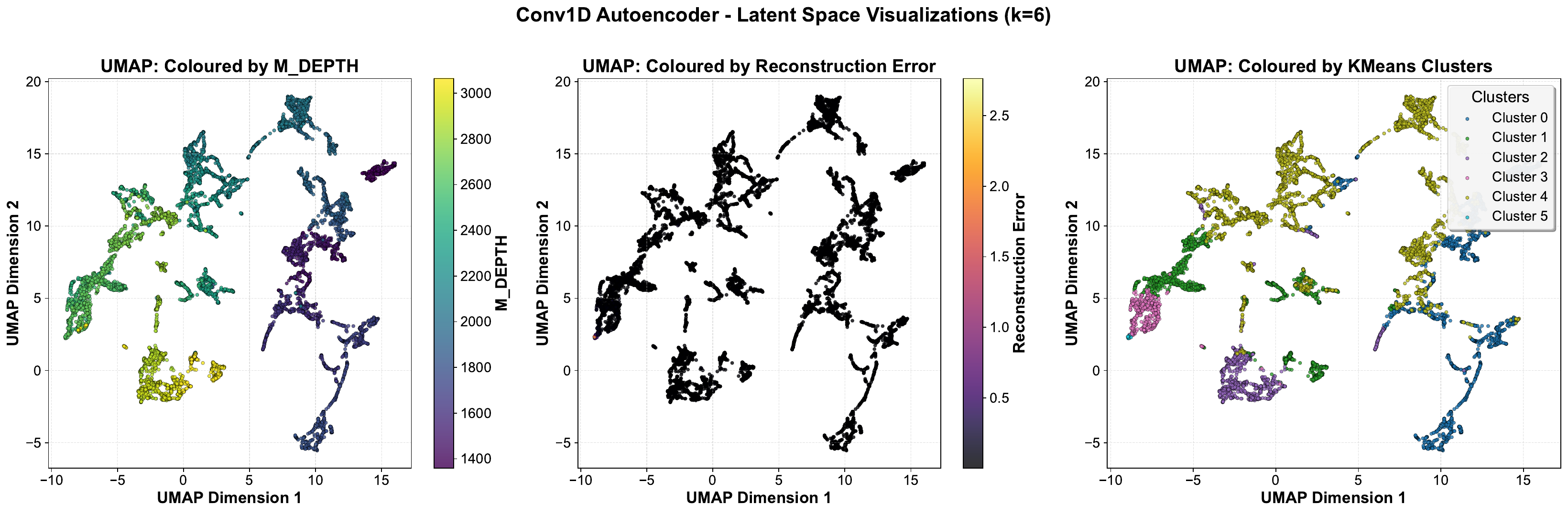}
    \caption{UMAP projections of the autoencoder bottleneck representations coloured by (a) depth, (b) reconstruction error and (c) final cluster assignment. The projections illustrate the organisation of the latent representations and their association with depth and reconstruction error, despite the absence of supervised geological labels during training.}
    \label{fig:umap_visualizations}
\end{figure*}

Figure~\ref{fig:umap_visualizations} presents two-dimensional UMAP projections of the autoencoder bottleneck representations, coloured by depth, reconstruction error and final cluster assignment. Although stratigraphic and lithological labels were not used during model training, the resulting embedding exhibits an organised structure, with groups of observations occupying distinguishable regions of latent space.

When coloured by depth, the samples display a gradual progression through the embedding, with neighbouring depth indices generally mapping to nearby regions. More than $80\%$ of consecutive depth samples remain within the same or an immediately adjacent cluster. This indicates that the learned representation retains a substantial degree of vertical organisation. The remaining transitions are spatially localised in the embedding, suggesting that changes in cluster membership are not distributed uniformly across the logged interval.

Colouring the embedding by reconstruction error provides an additional view of the latent structure. Samples with reconstruction errors below the median tend to occupy comparatively compact regions, whereas observations with higher errors occur more frequently near latent-space boundaries. These boundary regions correspond to the upper quartile of reconstruction errors, where error magnitudes increase by a factor of approximately two relative to the median. This association indicates that the samples that are less accurately reconstructed are also more frequently located near transitions between latent-space groups.

Finally, the cluster-coloured projection shows that the selected \(k = 6\) solution separates the principal regions of the embedding. The correspondence between the depth-coloured and cluster-coloured projections indicates that the clustering captures patterns associated with the vertical organisation of the measurements. The observed structure provides a basis for examining the depth distribution of the clusters and their associated petrophysical characteristics in the subsequent sections.

\subsection{Stratigraphic organisation from clustering}
\label{sec:sStratigraphic}

In this study, stratigraphic intervals and lithofacies are not inferred directly from the geometry of the latent space. Instead, the latent-space cluster assignments are projected back onto the depth domain for geological interpretation. Each latent vector corresponds to a depth-indexed multivariate log measurement, and clustering groups samples with similar petrophysical responses. The resulting depth profiles are therefore examined in terms of vertical continuity, interval thickness and changes in cluster membership. Lithofacies interpretations are subsequently assigned \emph{a posteriori}, based on the dominant petrophysical characteristics associated with each cluster.

\begin{figure*}[htbp!]
    \centering
    \includegraphics[width=\linewidth]{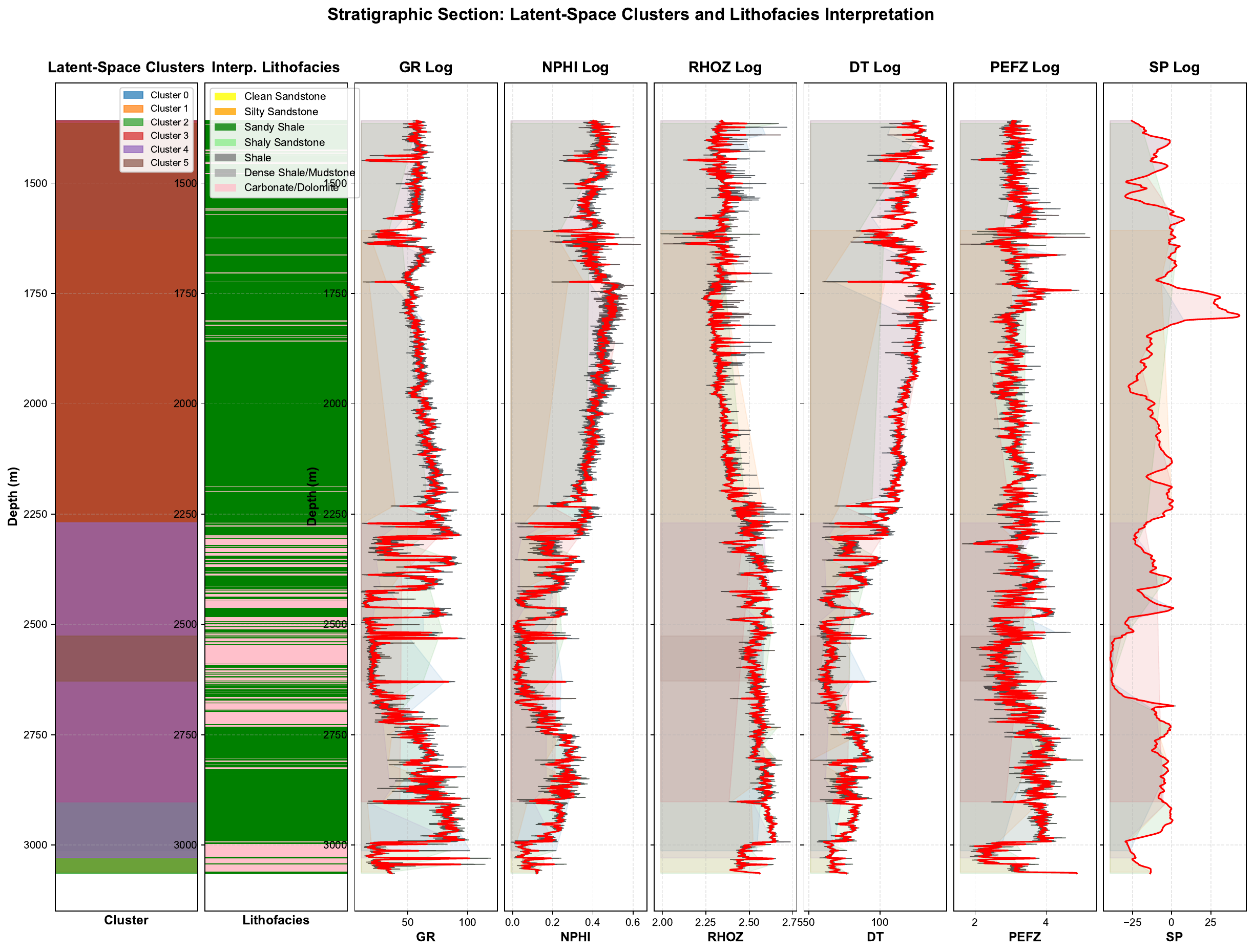}
    \caption{Stratigraphic section derived from latent-space clustering of raw well-log data. Clusters are plotted against depth using autoencoder bottleneck features trained on unfiltered logs. The section exhibits a high number of cluster transitions ($490$ boundaries) and narrow transition zones (mean width = $3.48$~m). Several clusters are internally discontinuous, and one cluster represents only $0.2\%$ of the samples, indicating a fragmented vertical partition that may be influenced by short-wavelength variability in the raw measurements.}
    \label{fig:stratigraphic_section_a}
\end{figure*}

\begin{figure*}[htbp!]
    \centering
    \includegraphics[width=\linewidth]{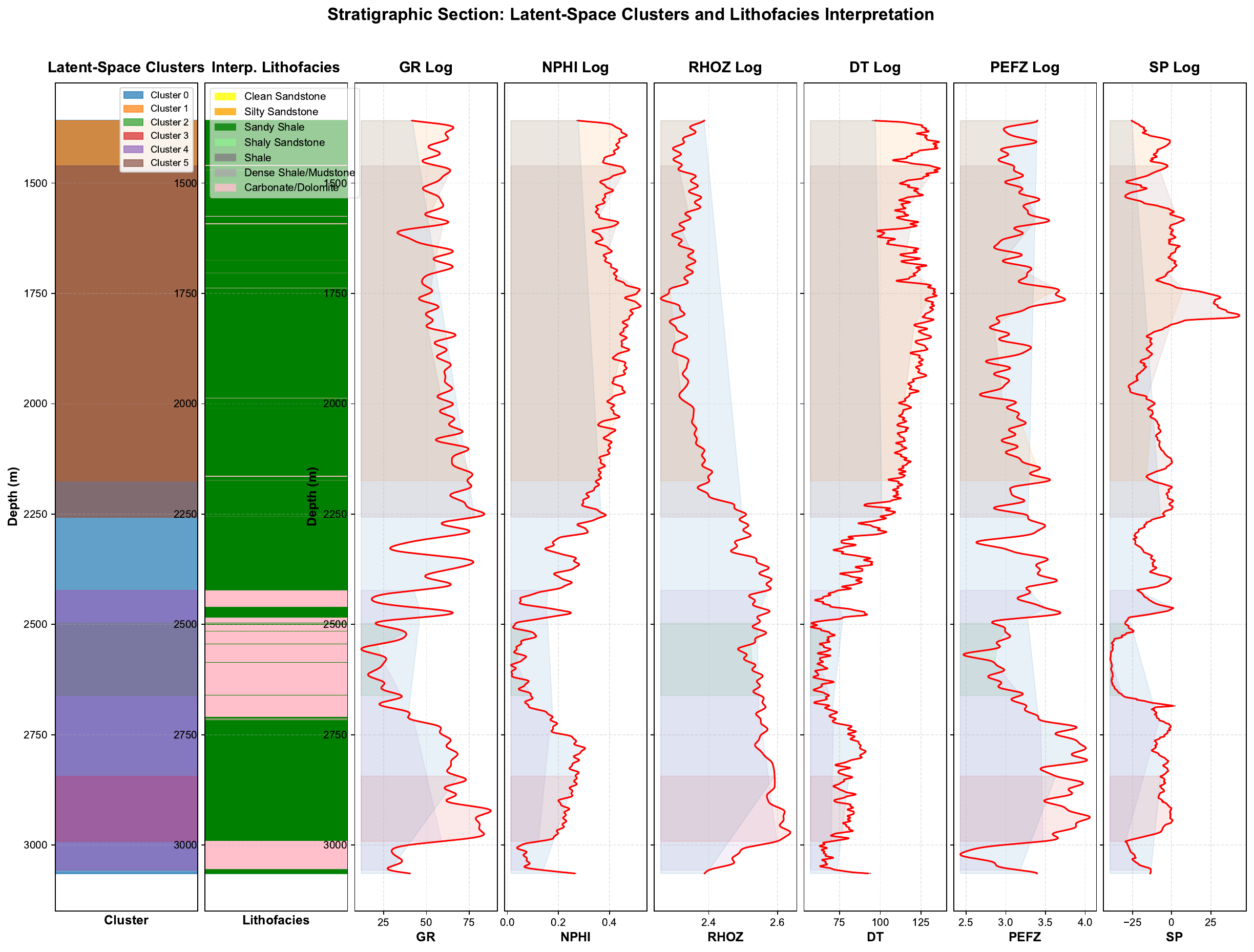}
    \caption{Stratigraphic section derived from latent-space clustering of FFT-denoised well-log data. Following frequency-domain filtering, the section displays greater vertical coherence, with $33$ cluster boundaries and a mean transition-zone width of $53.1$~m. The clusters occupy more substantial depth intervals, with the smallest reported cluster thickness exceeding $147$~m. The reduced frequency of cluster transitions indicates a less fragmented vertical partition following FFT-based filtering.}
    \label{fig:stratigraphic_section_b}
\end{figure*}

Figures~\ref{fig:stratigraphic_section_a} and~\ref{fig:stratigraphic_section_b} compare the depth-indexed cluster distributions obtained from raw and FFT-denoised well-log inputs, respectively. Both solutions were generated using the same autoencoder architecture and unsupervised clustering workflow. This provides a consistent basis for examining how signal conditioning is associated with changes in the resulting vertical cluster organisation.

For the raw well-log data, the clustering solution comprises six clusters with a mean silhouette score of $0.255$, indicating limited separation among some of the latent-space groups. The resulting depth profile contains $490$ detected cluster transitions across the logged interval, with an average transition-zone width of $3.48$~m. This frequent alternation between cluster assignments produces a fragmented vertical pattern. Given the short transition widths and the variability observed in the raw log responses, some of these transitions may reflect short-wavelength measurement fluctuations rather than distinct stratigraphic changes.

The cluster thickness statistics provide further insight into this fragmentation. Although some clusters span substantial cumulative depth ranges, including Cluster~$0$ with a thickness of $1654.6$~m and Cluster~$2$ with $1699.6$~m, their depth distributions are internally discontinuous and are interrupted by intervals assigned to other clusters. Cluster~$5$ comprises only $26$ samples, equivalent to $0.2\%$ of the dataset, over a reported thickness of $102$~m. Its small sample population indicates that this cluster represents a comparatively limited component of the raw-data partition. Such sparse clusters may arise from localised variations in the measured responses and should not automatically be interpreted as distinct geological units. Similar over-segmentation can occur when unsupervised clustering is applied to noisy petrophysical datasets without adequate signal conditioning \citep{hall2016facies, journel1993entropy}.

In comparison, the clustering solution obtained from FFT-denoised logs exhibits a substantially different vertical organisation. The number of detected cluster transitions decreases from $490$ to $33$, corresponding to a reduction of approximately $93\%$. The mean transition-zone width increases from $3.48$ to $53.1$~m, indicating that changes in cluster membership occur over broader depth intervals following filtering. These differences demonstrate a marked reduction in the fragmentation of the depth-indexed cluster profile.

The denoised cluster distribution also exhibits more substantial individual depth intervals. The reported cluster thicknesses range from approximately $147$ to $1706$~m, and the smallest cluster accounts for $5.6\%$ of the dataset. These characteristics contrast with the sparse cluster observed in the raw-data solution. The reduction in short-lived cluster assignments indicates that filtering changes the representation of local fluctuations in the multivariate measurements, resulting in a more vertically coherent partition.

The reduction in cluster transitions is consistent with the attenuation of short-wavelength variability in the input measurements. However, cluster transitions are properties of the unsupervised partition and should not be equated directly with independently identified geological boundaries. Genuine thin beds and sharp lithological contacts can also contribute to short-wavelength variations in well-log responses. Therefore, the reduction from $490$ to $33$ does not, by itself, establish that every removed transition was non-geological or that all individual geological boundaries have been preserved. The result is interpreted primarily as a reduction in cluster fragmentation and an increase in the vertical continuity of the data-driven partition.

At the lithofacies scale, both clustering solutions resolve two dominant petrophysical groupings, interpreted as Sandy Shale and Carbonate/Dolomite. Their relative proportions and vertical distributions are compared between the raw and denoised cases. For the raw data, Sandy Shale accounts for $78.0\%$ of the samples, while Carbonate/Dolomite accounts for $22.0\%$. Although both groups are represented, their depth distributions are highly interleaved, consistent with the fragmented cluster structure observed in Fig.~\ref{fig:stratigraphic_section_a}.

Following FFT denoising, the overall facies proportions remain broadly comparable, with Sandy Shale accounting for $80.5\%$ and Carbonate/Dolomite for $19.5\%$ of the samples. However, their vertical distributions become more organised. Carbonate-dominated clusters are concentrated within more clearly defined depth intervals, particularly between approximately $2420$ and $3060$~m. This depth localisation is consistent with the presence of carbonate-rich intervals within the predominantly clastic succession interpreted from the Well C measurements. The extent to which these intervals correspond to regionally extensive geological units cannot be established from the present single-well dataset.

Taken together, the results show that FFT-based filtering is associated with a substantial change in the vertical organisation of the latent-space clusters. The reduction in cluster transitions, increase in transition-zone width and more structured depth distribution of the interpreted facies indicate that the denoised inputs produce a less fragmented vertical partition than the raw inputs. These findings support the use of signal conditioning as a preprocessing step for unsupervised interpretation of well-log measurements. Nevertheless, the resulting intervals should be regarded as log-derived stratigraphic interpretations within Well C, rather than independently confirmed geological units or laterally continuous formations \citep{yilmaz2001, sacchi1996estimation}.

\subsection{Lithofacies characterisation}
\label{sec:lithofacies}

The petrophysical characteristics of the latent-space clusters provide the basis for the lithofacies interpretations. Each cluster represents a group of depth samples with similar multivariate log responses. Facies attribution is therefore performed \emph{a posteriori} by examining cluster-averaged values and variability in GR, NPHI, bulk density (RHOZ) and sonic transit time (DT), and comparing these responses with established petrophysical expectations for siliciclastic and carbonate lithologies.

\begin{figure*}[htbp!]
    \centering
    \includegraphics[width=\linewidth]{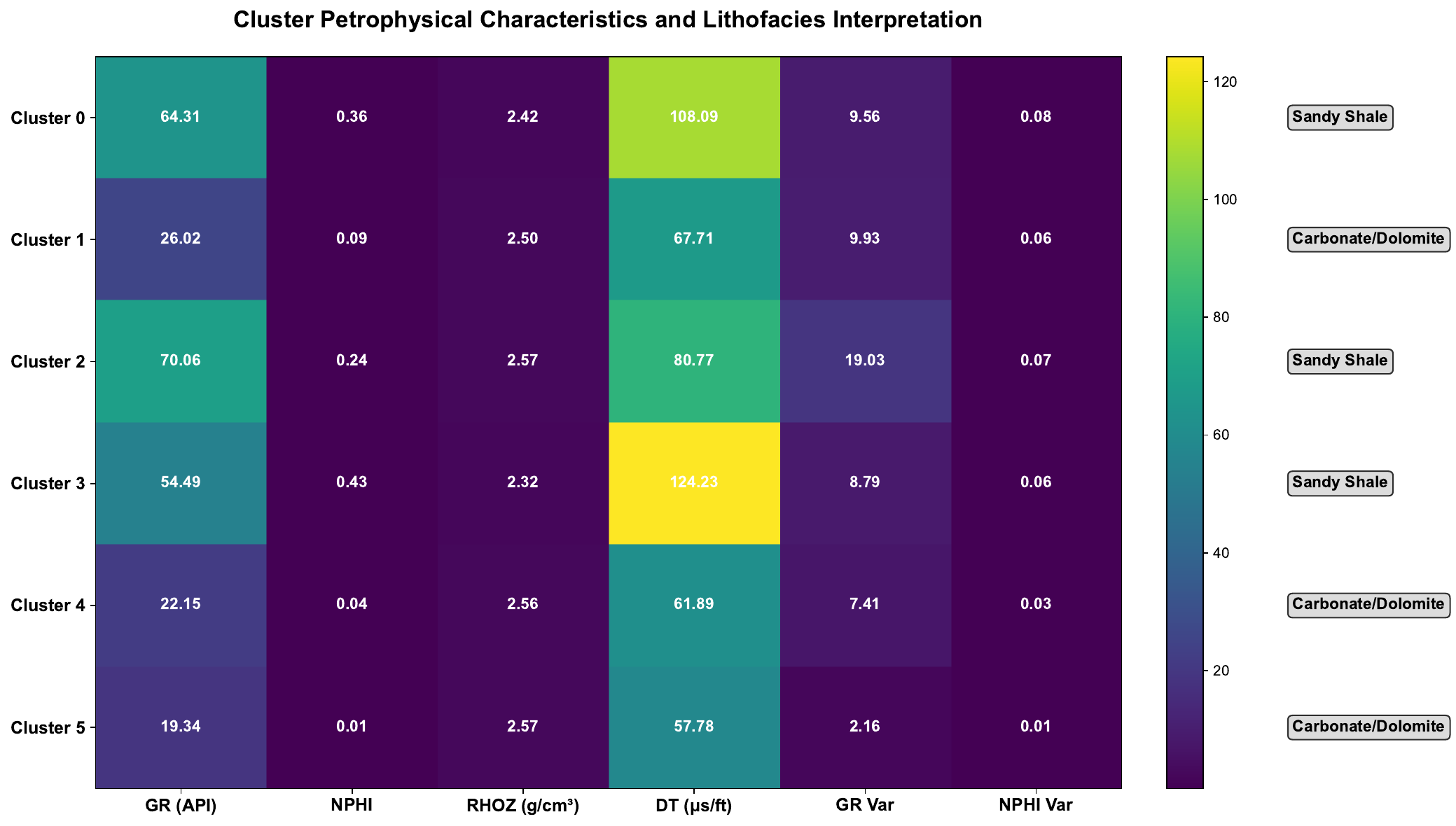}
    \caption{Cluster-averaged petrophysical characteristics for latent-space clusters derived from raw well-log inputs. The heatmap summarises the mean values of gamma ray (GR), neutron porosity (NPHI), bulk density (RHOZ), sonic transit time (DT) and associated variances for each cluster. Facies labels are assigned \emph{a posteriori} based on the characteristic log responses. The raw-log case exhibits pronounced intra-cluster variability and uneven cluster populations, indicating a fragmented representation of the petrophysical measurements.}
    \label{fig:cluster_petrophysical_heatmap_a}
\end{figure*}

\begin{figure*}[htbp!]
    \centering
    \includegraphics[width=\linewidth]{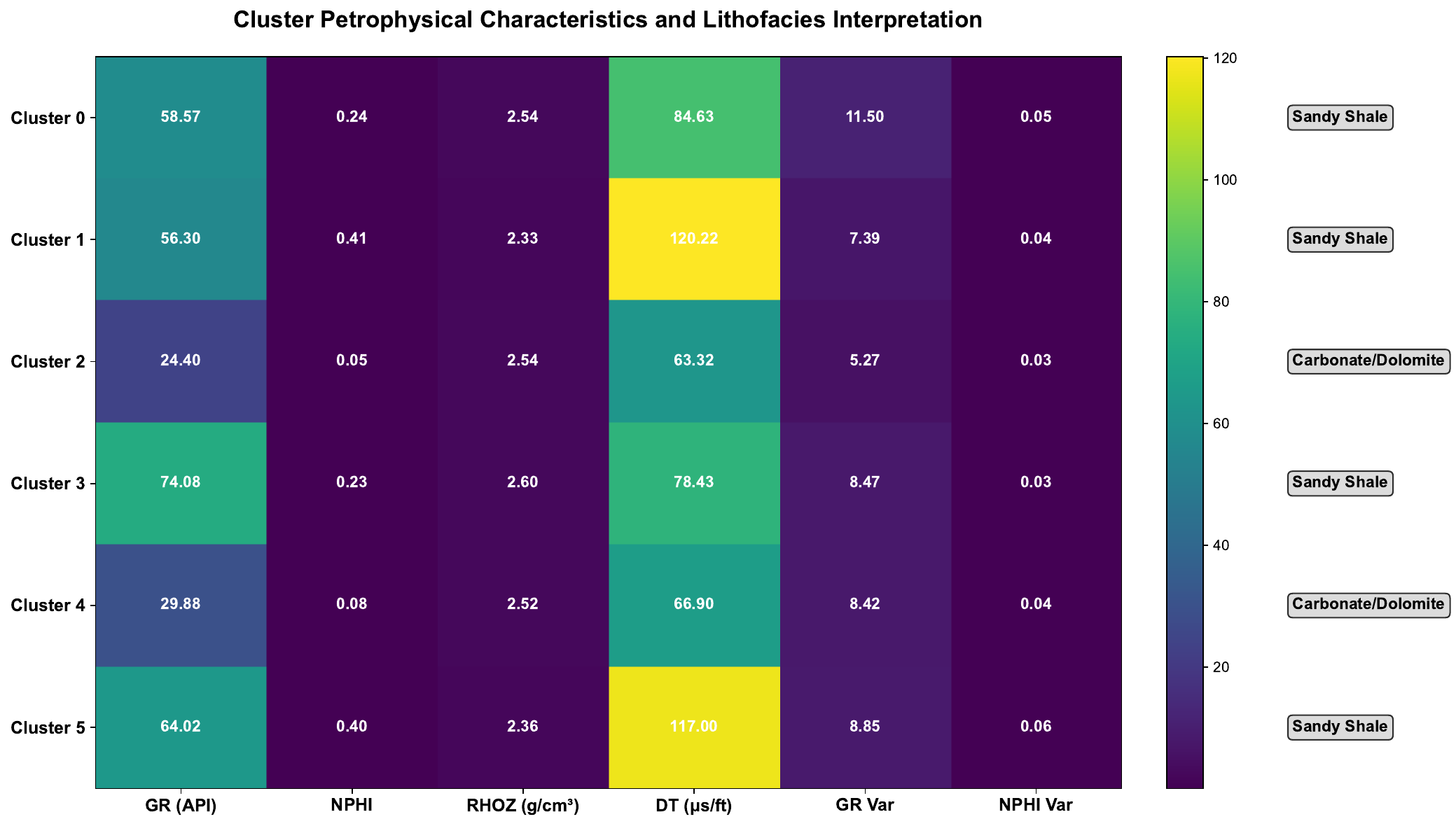}
    \caption{Cluster-averaged petrophysical characteristics for latent-space clusters derived from FFT-denoised well-log inputs. Compared with the raw-log case, the clusters exhibit reduced internal variability and more distinct petrophysical responses associated with the interpreted Sandy Shale and Carbonate/Dolomite groupings. The denoised workflow produces more consistent cluster-level characteristics and more balanced cluster populations.}
    \label{fig:cluster_petrophysical_heatmap_b}
\end{figure*}

For the raw-log case (Fig.~\ref{fig:cluster_petrophysical_heatmap_a}), clusters interpreted as Sandy Shale (Clusters $0$, $2$ and $3$) exhibit elevated GR values ($54$ to $70$~API) and moderate to high NPHI ($0.24$ to $0.43$). These responses are consistent with clay-rich siliciclastic formations containing variable porosity. However, the clusters exhibit substantial internal variability in RHOZ ($2.32$ to $2.57$~g~cm$^{-3}$) and DT ($81$ to $124$~\si{\micro\second}~ft$^{-1}$), indicating a broad range of density and acoustic responses within the interpreted facies group.

The clusters interpreted as Carbonate/Dolomite (Clusters $1$, $4$ and $5$) are characterised by lower GR values ($19$ to $26$~API), reduced NPHI ($0.01$ to $0.09$) and higher bulk densities ($2.50$ to $2.58$~g~cm$^{-3}$). These responses are consistent with relatively clean, low-porosity lithologies. However, the raw-data solution includes an unevenly populated carbonate-like cluster, with Cluster~$5$ representing only $0.2\%$ of the samples. Its limited population and the associated variation in DT ($58$ to $68$~\si{\micro\second}~ft$^{-1}$) indicate that the corresponding partition should be interpreted cautiously. The observed cluster may reflect a localised petrophysical response rather than a sufficiently extensive interval to support a separate geological interpretation.

The FFT-denoised case (Fig.~\ref{fig:cluster_petrophysical_heatmap_b}) exhibits more compact cluster-level petrophysical characteristics and clearer separation between the two interpreted facies groups. Sandy Shale clusters (Clusters $0$, $1$, $3$ and $5$) retain elevated GR values ($56$ to $74$~API) and higher NPHI ($0.23$ to $0.42$), while their RHOZ ($2.33$ to $2.60$~g~cm$^{-3}$) and DT ($78$ to $120$~\si{\micro\second}~ft$^{-1}$) responses show comparatively narrower distributions. This reduction in intra-cluster variability indicates that the denoised input produces more internally consistent petrophysical groupings under the adopted clustering configuration.

The Carbonate/Dolomite clusters (Clusters $2$ and $4$) retain lower GR values ($24$ to $30$~API), low NPHI ($0.05$ to $0.08$) and relatively high bulk densities ($\approx 2.52$ to $2.54$~g~cm$^{-3}$). Together, these clusters account for nearly $20\%$ of the dataset and occupy more clearly defined depth intervals than their raw-data counterparts. Their petrophysical responses are consistent with the interpretation of carbonate-rich intervals within the logged succession. However, without independent core, image-log or additional well data, the specific lithological composition and regional extent of these intervals remain unconfirmed.

\begin{figure*}[htbp!]
    \centering
    \includegraphics[width=\linewidth]{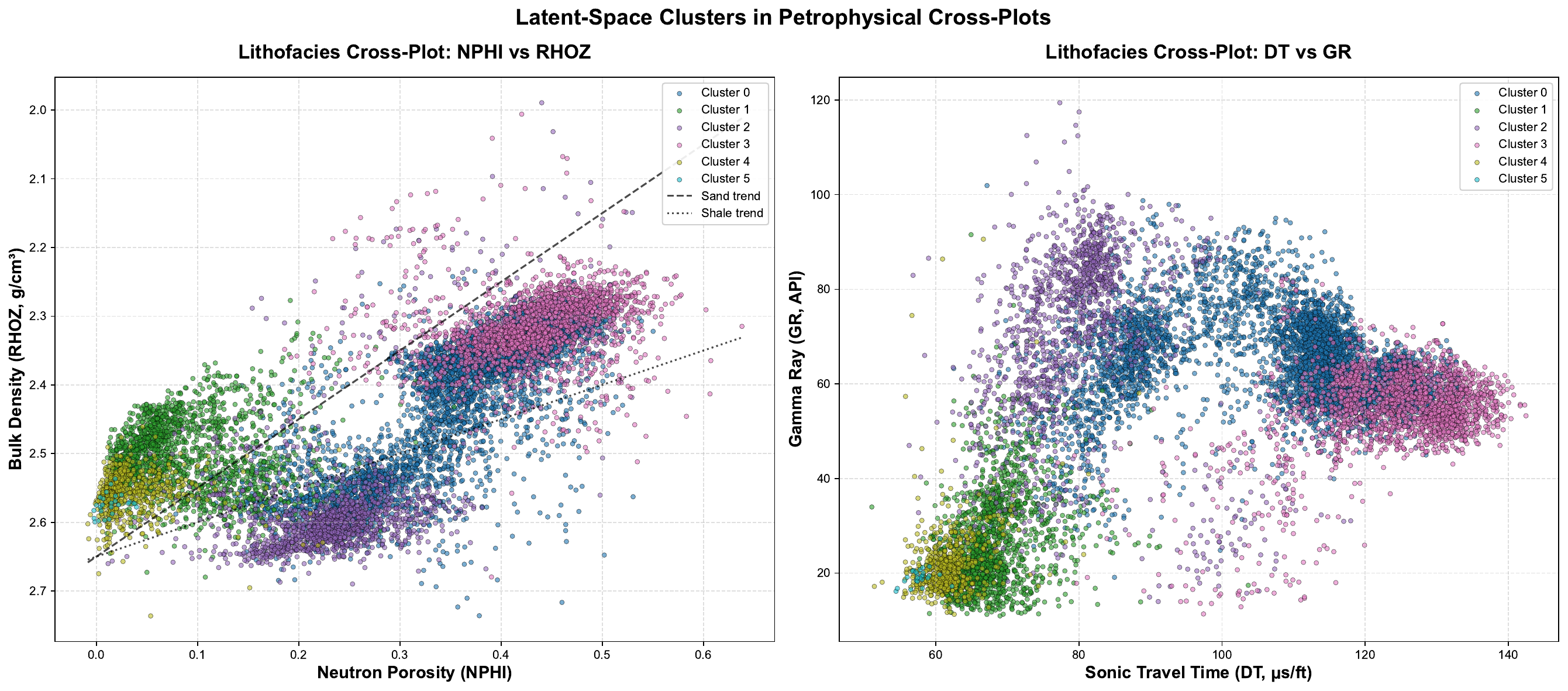}
    \caption{Lithofacies cross-plots for latent-space clusters. Cross-plots of key petrophysical parameters, including GR--NPHI and RHOZ--DT, are coloured by cluster membership. The FFT-denoised clusters occupy comparatively compact and distinct regions of petrophysical space, illustrating changes in cluster separation relative to the raw-log case.}
    \label{fig:lithofacies_crossplots}
\end{figure*}

The lithofacies cross-plots (Fig.~\ref{fig:lithofacies_crossplots}) provide an additional petrophysical consistency assessment of the cluster interpretations. In GR--NPHI and RHOZ--DT space, the denoised clusters occupy comparatively distinct regions, with less overlap between the interpreted Sandy Shale and Carbonate/Dolomite groups than in the raw-log case. The Sandy Shale clusters generally exhibit higher GR and NPHI responses, whereas the carbonate-like clusters are associated with lower GR, lower NPHI and higher bulk density. These relationships are consistent with the petrophysical characteristics used to assign the facies labels.

The cross-plots should not, however, be regarded as independent geological validation because they are derived from the same petrophysical measurements used to construct the latent representations and clustering solution. They demonstrate the internal consistency of the cluster interpretations in petrophysical parameter space, but do not independently confirm the lithological identities of the inferred groups. Such confirmation would require additional geological evidence, including core descriptions, borehole image logs or comparable measurements from other wells.

Overall, the lithofacies results indicate that FFT-based filtering changes the statistical organisation of the petrophysical measurements and the resulting cluster assignments. Although the proportions of the two interpreted facies groups remain broadly similar between the raw and denoised cases, the denoised workflow produces more internally consistent cluster-level responses and a more organised vertical distribution. These results demonstrate the potential of the proposed workflow for log-derived facies characterisation in Well C. The inferred facies associations should nevertheless be regarded as interpretations based on petrophysical responses, rather than independently verified lithological classifications.

\section{Conclusion}
\label{sec:conc}

This study investigated the role of FFT-based signal conditioning in the unsupervised interpretation of multivariate well-log measurements from Well C, Offshore Keta Basin. By integrating frequency-domain filtering with convolutional autoencoder-based representation learning and K-means clustering, the study examined how the quality of the input measurements influences the organisation and geological interpretability of learned petrophysical patterns. The findings establish that signal conditioning is an important consideration in unsupervised well-log analysis, as changes to the input signals can substantially influence the structure and vertical organisation of the resulting clusters.

The principal contribution of this work is to demonstrate the value of evaluating denoising beyond the reconstruction of individual log profiles. The analysis shows that FFT-based conditioning influences the multivariate relationships and latent representations from which depth-dependent cluster patterns are derived. The resulting groupings exhibit more coherent vertical organisation and distinguishable petrophysical characteristics associated with sandy shale and carbonate-rich intervals. These findings highlight the potential of combining signal processing and representation learning to extract more organised petrophysical information from noisy well-log measurements, particularly in geological settings where direct subsurface observations are limited.

The study is motivated by the limited availability of core-based geological information in the Offshore Keta Basin, which restricts independent calibration of interpretations derived from well logs. In this context, the proposed framework provides a systematic means of examining and characterising patterns within the available petrophysical measurements. However, the inferred facies remain log-derived interpretations rather than independently verified lithological classifications. Their geological validity cannot be established conclusively without comparison against independent evidence, such as core descriptions or borehole image logs.

The scope of the investigation is also restricted to a single vertical well. Accordingly, the findings establish the behaviour of the proposed workflow within Well C and support interpretations of vertical organisation, but do not demonstrate lateral continuity, inter-well correlation or regional facies distribution. These distinctions are important when considering the broader geological applicability of the results.

Future research should extend the analysis to additional wells and incorporate independent geological information, including core descriptions, borehole image logs and available stratigraphic constraints. Such investigations would enable more rigorous assessment of the geological validity of the inferred facies, the transferability of the learned representations across boreholes and the applicability of the framework to broader subsurface characterisation.

Overall, this study demonstrates that the integration of FFT-based signal conditioning and unsupervised representation learning provides a useful methodological approach for investigating geological patterns in noisy well-log data. Its significance lies in showing how the conditioning of measured signals influences the subsequent organisation of petrophysical information, while recognising that independent geological calibration remains essential for establishing the validity and broader applicability of the resulting interpretations.

\section*{Acknowledgments}
The authors express their gratitude to GNPC for generously supplying the essential well-log data crucial to the success of this Ph.D. research. 
Appreciation is extended to the Research Groups at the Earth Science Department, University of Ghana, and the Ghana Space Science and Technology Institute for their valuable insights and feedback. 
Special thanks from H. A. to Ms. Caroline Edinam Doe's for recognising her assistance in creating the study area map.
T.A-N, J.B.-T, and D.A. are grateful to the French Embassy in Ghana for their support through the Artificial Intelligence for Sustainable Development (AI4SD) initiative.

\section*{Declaration of competing interests}
The authors declare that they have no known competing financial interests or personal relationships that could have appeared to influence the work reported in this paper.

\section*{Data availability}
The authors do not have permission to share data.

% \appendix
% \section{My Appendix}
% Appendix sections are coded under \verb+\appendix+.

% \verb+\printcredits+ command is used after appendix sections to list 
% author credit taxonomy contribution roles tagged using \verb+\credit+ 
% in frontmatter.

\printcredits

% \bibliographystyle{cas-model2-names}

% \bibliography{cas-refs}

\end{document}